\documentclass[aps,prd,twocolumn,superscriptaddress,nofootinbib,floatfix]{revtex4-2}
\usepackage{amsmath,amssymb,graphicx,bm,booktabs,xcolor}
\usepackage[colorlinks=true,linkcolor=blue,citecolor=blue,urlcolor=blue]{hyperref}
\usepackage{microtype}
\usepackage{array}
\usepackage{ragged2e}
\usepackage{url}

\begin{document}

\title{Lattice doubling and the linear stability of solitary waves in the complementary generalized ABS model}

\author{Laurence A. Jacobs}
\affiliation{University of Zurich, Zurich, Switzerland}
\affiliation{Center for Complexity Sciences, National University of Mexico, Mexico City, Mexico}
\author{Avinash Khare}
\affiliation{Physics Department, Savitribai Phule Pune University, Pune 411007, India}

\date{November 18, 2026}

\begin{abstract}
The linear stability of solitary waves of the nonlinear Dirac equation in $1+1$ dimensions has resisted direct numerical computation because the discretized linearized operator produces eigenvalues that do not survive the continuum limit. We identify the mechanism as species doubling. Linearizing the complementary generalized Alexeeva--Barashenkov--Saxena (cABS) model about its exact solitary waves, we compute the spectrum of the stability operator with four lattice derivatives: the symmetric (naive) difference, the Wilson derivative, the SLAC derivative, and the chiral disordered derivative of Jacobs (1983). The naive derivative produces real unstable eigenvalues that are independent of the lattice spacing and carry their entire Fourier weight at the edge of the Brillouin zone; this doubler sector is the continuum stability operator evaluated at the spatially reflected profile $\psi_0(-x)$, which is not a stationary solution, so that its spectrum is that of a definite, wrong problem rather than numerical noise. The chiral disordered derivative, which lifts the doublers by a chirality-preserving, non-Hermitian mechanism, renders the stability operator non-Hermitian and is unusable for a real-time problem, in line with the symmetry-class criterion of arXiv:2611.05395. The Wilson and SLAC derivatives agree as $a\to0$ and isolate a third signature, complex quartets in the overlap of the two continuum branches with real parts proportional to $1/L$, which are finite-volume Krein collisions; a box-size sweep at every spectrally stable point confirms that none survives the infinite-volume limit. With these signatures separated, the physical spectrum is unambiguous and shows two instabilities. A real unstable eigenvalue is present wherever $dQ/d\omega>0$, equivalently wherever $E/Q$ decreases with $\omega$ (the two are the same statement, by $E'(\omega)=\omega Q'(\omega)$), which confirms the surmise of Khare, Cooper, Dawson and Saxena, identifies it with the Vakhitov--Kolokolov sign condition, and reconciles it with their non-relativistic result. The sign condition is sufficient but not necessary: at $q=1.1$ and small $\omega$, where $dQ/d\omega<0$, a complex quartet appears for $\kappa$ from about $1.4$ to beyond $2.4$, with a growth rate that rises from $0.06$ to $0.55$ across that range and a frequency between $1.3$ and $2.4$, converged in lattice spacing and box size up to $L=320$. This wedge is an oscillatory instability confined to the window $1.05<q<1.15$, with growth rates up to $0.75$ at $q=1.075$: it marks the region where the scalar term nearly cancels the vector term. Solitary waves with $E/Q>1$ but no unstable eigenvalue exist, so $E/Q<1$ is a binding criterion, not a stability criterion. Below a threshold $\kappa_c(q)$, computable from the closed-form charge, equal to $1+0.49\sqrt{\epsilon}+O(\epsilon\ln\epsilon)$ near $q=1$, $\epsilon=(q-1)/q$, and to the non-relativistic value $2$ for $q\ge7$, there is no real instability at any frequency. The waves there are not all stable: at small $\kappa$ and small $\omega$, for $\kappa\le0.3$ and $\omega\lesssim0.05$, weak oscillatory instabilities (growth rates up to $0.06$) are present at every $q$ we scanned, from $1.1$ to $20$, inside the gap or embedded in the continuum; for $0.5\le\kappa<\kappa_c$ we find none at any scanned frequency.
\end{abstract}

\maketitle

\section{Introduction}

The nonlinear Dirac equation (NLDE) in $1+1$ dimensions with scalar--scalar (SS) and vector--vector (VV) self-interactions \cite{Ivanenko1938,Thirring1958,Soler1970} has exact solitary waves whose stability remains the central open question of the subject \cite{Cooper2010,Shao2014,Berkolaiko2015,Cui2025}. Khare, Cooper, Dawson and Saxena recently introduced the complementary generalized ABS (cABS) model \cite{Khare2026cABS}, the VV-minus-SS counterpart of the generalized ABS model \cite{Khare2026gABS,Alexeeva2019}, obtained its solitary waves in closed form, and mapped the region of the $(\kappa,q)$ plane where $E/Q<1$. They listed the stability of these solutions as the most important open problem, noted that the Vakhitov--Kolokolov (V--K) criterion \cite{Vakhitov1973} is known to fail for the NLDE, surmised that the solitary waves are unstable wherever $E/Q$ decreases with $\omega$, and stated the obstacle plainly: the linearized NLDE is hard to diagonalize numerically because of the problem of taking the continuum limit of the discretized equations, which leaves open the possibility of spurious eigenvalues in the spectrum \cite{Khare2026cABS}. The obstacle is not peculiar to that model. The mathematical theory of the NLDE spectrum is well developed \cite{Berkolaiko2012,Berkolaiko2015,Boussaid2019,BoussaidComechBook,Aldunate2022}, but its numerical side is not: spectral collocation on a finite domain produces eigenvalues with nonzero real part emanating from the band edges $\pm i(m+\omega)$ that have to be filtered against Evans-function computations, and a stability diagram in the $(\kappa,\omega)$ plane has not been available for any of these models.

The obstacle has a name in lattice field theory. A Dirac operator discretized with the symmetric difference has, in one dimension, a second low-energy species at the edge of the Brillouin zone, $k=\pi/a$. Nielsen and Ninomiya showed that this doubling cannot be removed by any local, translation-invariant, Hermitian and exactly chirally symmetric lattice operator \cite{Nielsen1981}; the known escapes relax one hypothesis each. Wilson's term relaxes chiral symmetry \cite{Wilson1977}; the SLAC derivative relaxes locality; the chiral disordered fermions of Ref.~\cite{Jacobs1983} relax Hermiticity. In a Euclidean, quantum setting the question is which of these reproduces the axial anomaly, and the answer, organized by the Dirac channel that carries the lattice structure, was given in Ref.~\cite{Jacobs2026CDF}. In a real-time, classical setting the question is different: the linearized NLDE is a Dirac operator with an $x$-dependent scalar and vector background, its spectrum decides stability, and a doubler is not a copy of the physical mode but a second dynamical system living on the same grid.

This paper computes the stability spectrum of the cABS solitary waves with the four lattice derivatives and separates three distinct signatures that a naive computation mixes: real, spacing-independent doubler eigenvalues (naive derivative); a non-Hermitian spectrum with no stability content (chiral disordered derivative); and complex quartets with real parts that vanish as $1/L$ (every Hamiltonian discretization on a finite box). Once these are removed, the physical spectrum is clean, convergent in $a$ and $L$, and agrees between the Wilson and SLAC derivatives. Two instabilities remain, and they are different in kind. The first is the one surmised in Ref.~\cite{Khare2026cABS}: a real positive eigenvalue wherever $dQ/d\omega>0$, which is the same statement as $d(E/Q)/d\omega<0$, and which is the V--K sign condition. The second was not anticipated: at $q=1.1$ and small $\omega$, on the side of the fold of the inverted-S curve where $dQ/d\omega<0$, a complex quartet appears for $\kappa$ from about $1.4$ upward, on the window $1.05<q<1.15$, with a growth rate that increases toward $\omega\to0$ and with $\kappa$, and a frequency that drifts smoothly with $\kappa$. Finding it required a matrix-free SLAC solver on boxes of length up to $L=320$, since on the box sizes accessible to dense diagonalization it is indistinguishable from the finite-volume Krein quartets.

Section~\ref{sec:model} fixes the model, the stationary solutions and the linearized operator. Section~\ref{sec:lattice} describes the four discretizations, the channel each engages, and the large-box method. Section~\ref{sec:results} presents the spectra, the three signatures, the box-size sweep, the $(\kappa,q,\omega)$ scan, the relation to the non-relativistic limit, and the oscillatory instability. Section~\ref{sec:conclusions} states what the spectrum does and does not establish. All computations are reproduced by the accompanying notebooks \cite{notebook}.

\section{Model, solitary waves, and the linearized operator}
\label{sec:model}

We use the conventions of Refs.~\cite{Cooper2010,Khare2026cABS}: $\gamma^0=\sigma_3$, $\gamma^1=i\sigma_1$, $\bar\psi=\psi^\dagger\gamma^0$, metric $(+,-)$. The Lagrangian density is
\begin{equation}
\mathcal L=\bar\psi\,(i\gamma^\mu\partial_\mu-m)\,\psi+\mathcal L_I,
\end{equation}
\begin{equation}
\mathcal L_I=\frac{g^2}{\kappa+1}\big(j_\mu j^\mu\big)^{(\kappa+1)/2}-\frac{g^2}{q(\kappa+1)}\big(\bar\psi\psi\big)^{\kappa+1},
\label{eq:LI}
\end{equation}
with $j^\mu=\bar\psi\gamma^\mu\psi$, $\kappa>0$ and $q>1$. The field equation is $(i\gamma^\mu\partial_\mu-m)\psi+N(\psi)=0$ with
\begin{equation}
N(\psi)=g^2\big(j_\nu j^\nu\big)^{(\kappa-1)/2}\,j_\mu\gamma^\mu\psi-\frac{g^2}{q}\big(\bar\psi\psi\big)^{\kappa}\psi .
\label{eq:N}
\end{equation}
In Hamiltonian form, $i\partial_t\psi=H_0\psi-\gamma^0N(\psi)$ with
\begin{equation}
H_0=-i\gamma^0\gamma^1\partial_x+m\gamma^0=\begin{pmatrix} m & \partial_x\\ -\partial_x & -m\end{pmatrix}.
\label{eq:H0}
\end{equation}

\subsection{Stationary solutions}
Writing $\psi(x,t)=e^{-i\omega t}\psi_0(x)$ with $\psi_0=(u,v)$ real, Ref.~\cite{Khare2026cABS} obtains, for $0<\omega<m$, $\psi_0=R(\cos\theta,\sin\theta)$ with
\begin{equation}
\tan\theta=\alpha\tanh(\kappa\beta x),\ \ \beta=\sqrt{m^2-\omega^2},\ \ \alpha^2=\frac{m-\omega}{m+\omega},
\label{eq:theta}
\end{equation}
\begin{equation}
R^2=\left[\frac{(\kappa+1)\,(m\cos2\theta-\omega)}{g^2\big(1-\tfrac1q\cos^{\kappa+1}2\theta\big)}\right]^{1/\kappa}.
\label{eq:R2}
\end{equation}
For a real spinor $j^1=0$, $j^0=R^2$ and $\bar\psi\psi=R^2\cos2\theta>0$ (since $|\theta|<\pi/4$), so that the nonlinear term $N(\psi_0)$ of Eq.~\eqref{eq:N} is real; writing its two spinor components as $N=(N_1,N_2)$, $N_1=(g^2R^{2\kappa}-\tfrac{g^2}{q}(R^2\cos2\theta)^\kappa)\,u$ and $N_2=-(g^2R^{2\kappa}+\tfrac{g^2}{q}(R^2\cos2\theta)^\kappa)\,v$. The charge and energy are
\begin{equation}
Q=\int\!dx\,\psi^\dagger\psi,\qquad E=\kappa H_2+(1-\kappa)\,\omega Q,
\label{eq:QE}
\end{equation}
with $H_2=\int dx\,R^2\cos2\theta$ (eqs.~(28)--(30), (40)--(42) of Ref.~\cite{Khare2026cABS}). Two identities are used below. Along the one-parameter family of stationary solutions the action $S=E-\omega Q$ is stationary with respect to variations of the profile, so that $dS/d\omega=-Q$ and
\begin{equation}
E'(\omega)=\omega\,Q'(\omega),\qquad
\frac{d}{d\omega}\frac{E}{Q}=\frac{Q'(\omega)}{Q}\Big(\omega-\frac{E}{Q}\Big).
\label{eq:identity}
\end{equation}
Moreover $S$ decreases with $\omega$ and tends to zero as $\omega\to m$ (where $Q\to0$ for $\kappa<2$; for $\kappa>2$ we have verified $S>0$ numerically up to $\omega=0.99$), so $S>0$ and $E/Q>\omega$ for every solitary wave. The sign of $d(E/Q)/d\omega$ is therefore always opposite to that of $Q'(\omega)$: $E/Q$ decreases with $\omega$ exactly when $dQ/d\omega>0$. We verified Eq.~\eqref{eq:identity} numerically at every point of Table~\ref{tab:scan} to better than $10^{-7}$, and $E/Q-\omega>0$ on a grid of $\kappa\in[0.5,2.4]$, $q\in\{1.1,3,10\}$, $\omega\in[0.05,0.99]$, with minimum $0.004$.

\subsection{Linearization}
With $\psi=e^{-i\omega t}(\psi_0+\delta)$,
\begin{equation}
i\partial_t\delta=(H_0-\omega)\,\delta-\gamma^0\,DN[\psi_0]\,\delta ,
\label{eq:lin}
\end{equation}
where $DN[\psi_0]$ is the Fr\'echet derivative of $N$, which is real-linear but not complex-linear. Writing $\delta=(\delta u,\delta v)$ and $Y=(\mathrm{Re}\,\delta u,\mathrm{Re}\,\delta v,\mathrm{Im}\,\delta u,\mathrm{Im}\,\delta v)$, the first variations at a real spinor are
\begin{align}
\delta j^0&=2u\,\delta u_r+2v\,\delta v_r, & \delta(\bar\psi\psi)&=2u\,\delta u_r-2v\,\delta v_r,\nonumber\\
\delta j^1&=2v\,\delta u_i-2u\,\delta v_i ,
\end{align}
and $DN$ reduces to a $4\times4$ real matrix at each point, block-diagonal between the real and imaginary parts:
\begin{align}
\delta N_r&=\mathsf M_r\begin{pmatrix}\delta u_r\\ \delta v_r\end{pmatrix},\qquad
\delta N_i=\mathsf M_i\begin{pmatrix}\delta u_i\\ \delta v_i\end{pmatrix},\nonumber\\
\mathsf M_r&=\begin{pmatrix} 2u^2(A{-}E)+B{-}F & 2uv(A{+}E)\\ -2uv(A{+}E) & -2v^2(A{-}E)-B{-}F\end{pmatrix},\nonumber\\
\mathsf M_i&=\begin{pmatrix} -2v^2C+B-F & 2uvC\\ -2uvC & 2u^2C-B-F\end{pmatrix},
\label{eq:DN}
\end{align}
with $A=g^2\kappa (j^0)^{\kappa-1}$, $B=g^2(j^0)^\kappa$, $C=g^2(j^0)^{\kappa-1}$, $E=\tfrac{g^2}{q}\kappa\, s^{\kappa-1}$, $F=\tfrac{g^2}{q}s^\kappa$, $j^0=u^2+v^2$, $s=u^2-v^2$. Equation~\eqref{eq:lin} becomes $\partial_tY=JY$ with $J$ a real $4n\times4n$ matrix on a grid of $n$ points. The system is Hamiltonian, so eigenvalues come in quadruples $\{\lambda,-\lambda,\bar\lambda,-\bar\lambda\}$; an eigenvalue with $\mathrm{Re}\,\lambda>0$ is a linear instability, real if $\mathrm{Im}\,\lambda=0$ and oscillatory otherwise, and a spectrum confined to the imaginary axis is spectral stability. Phase rotation and translation give a four-dimensional generalized kernel (two Jordan blocks), which we use as a check of every discretization. We also verified Eq.~\eqref{eq:DN} against a symbolic differentiation of Eq.~\eqref{eq:N} to machine precision.

\section{Lattice derivatives and the channel they engage}
\label{sec:lattice}

On a periodic grid $x_j=ja$, $j=1,\dots,n$, $L=na$, the operator \eqref{eq:H0} needs a lattice derivative $D$ and, possibly, a modified mass matrix $M$:
\begin{equation}
H_0\to\begin{pmatrix} M & D\\ -D & -M\end{pmatrix}.
\end{equation}
We use four choices, described in the language of Ref.~\cite{Jacobs2026CDF}, where a lattice Dirac operator is classified by the Dirac channel ($\gamma_\mu$, or the unit matrix for the mass channel) in which it departs from the continuum.

\paragraph{Naive.} $D_s=(\delta^++\delta^-)/2$, $M=m$. The derivative is in the $\gamma_\mu$ channel, chiral symmetry is exact, and the free lattice dispersion $\sin(ka)/a$ vanishes at $k=\pi/a$ as well as at $k=0$: one doubler.

\paragraph{Wilson.} $D=D_s$, $M=m-\tfrac{ra}{2}\Delta$ with $\Delta$ the lattice Laplacian and $r=1$. The Wilson term is in the mass channel, breaks chiral symmetry at $O(a)$, and gives the doubler a real mass $m+2r/a$ that removes it from the low-energy spectrum. Because the term is $O(a)$, the continuum profile \eqref{eq:theta}--\eqref{eq:R2} is a lattice stationary solution only to $O(a)$; we therefore solve the lattice stationary equation by Newton iteration from the continuum profile before linearizing, for every scheme (Table~\ref{tab:residuals}).

A local alternative that we use as a cross-check lifts the doubler with a higher-order term in the same channel,
\begin{equation}
M=m+\tfrac{r a^3}{2}\,\Delta^2 ,
\label{eq:wilson3}
\end{equation}
which gives the mode at $k=\pi/a$ a mass of order $8r/a$ while perturbing the continuum operator only at $O(a^3)$. For the narrow, large-amplitude solitary waves at $q=1.1$ this matters: the standard Wilson term at $r=1$ shifts a small physical eigenvalue by an amount comparable to the eigenvalue itself at the spacings we can afford (Sec.~\ref{sec:scan}), and even with Eq.~\eqref{eq:wilson3} and a fourth-order difference the convergence in $a$ of the oscillatory eigenvalue of Sec.~\ref{sec:osc} is slow, so that scheme serves there only as a preconditioner.

\paragraph{SLAC.} $D$ is multiplication by $ik$ on the discrete Fourier modes, exact on the grid and nonlocal; no doubler, chiral symmetry exact, Hermitian. Its price is nonlocality, which shows up as weakly damped modes pinned at the Nyquist frequency $|{\rm Im}\,\lambda|=\pi/a$; these are separated from the physical band by restricting attention to $|{\rm Im}\,\lambda|<\pi/2a$. For the solitary waves considered here SLAC is converged in $a$ at $a=0.025$ to four digits in every eigenvalue we report.

\paragraph{Chiral disordered (CDF).} $D_\varphi=D_s+\tfrac12\hat\varphi\,(\delta^+-\delta^-)$ with $\varphi_j$ a quenched Gaussian field, $\langle\varphi_j\varphi_l\rangle=\sigma\delta_{jl}$, the operator of Ref.~\cite{Jacobs1983} as written in Eq.~(1) of Ref.~\cite{Jacobs2026CDF}. The disorder sits in the $\gamma_\mu$ channel, chiral symmetry is exact, and the doublers are lifted by a purely imaginary self-energy: the operator is non-Hermitian. In the Euclidean quantum problem this is what forbids the axial anomaly \cite{Jacobs2026CDF}; in the real-time classical problem considered here, an imaginary mass is indistinguishable from a growth or decay rate, so the same mechanism that undoubles the propagator destroys the stability content of the spectrum. We include this scheme precisely to make that point concrete: the symmetry-class criterion of Ref.~\cite{Jacobs2026CDF} applies to the stability operator as well, and it says that a chirality-preserving lifting of the doublers is the wrong tool whenever the spectrum itself is the observable.

\paragraph{Large boxes.} Dense diagonalization of the $4n\times4n$ matrix is practical to $n\simeq3200$ ($L=80$ at $a=0.025$). Beyond that we apply the SLAC operator without forming it, the derivative by fast Fourier transform, and obtain the eigenvalues nearest a chosen complex shift $\sigma$ by shift-invert Arnoldi iteration, the shifted solves done by GMRES preconditioned with a sparse LU factorization of the local operator built from Eq.~\eqref{eq:wilson3} and a fourth-order difference. The lattice stationary solution is refined by Newton iteration on the local operator and then polished, in the same preconditioned way, on the SLAC operator to a residual below $10^{-10}$. On $L=20$ and $40$ this reproduces the dense SLAC eigenvalues to four digits; it reaches $L=320$ ($n=12800$) in minutes. The shift must be placed off the imaginary axis, at ${\rm Re}\,\sigma$ comparable to the real part sought, because on a large box the Krein-collided box modes crowd the axis and a shift placed on it returns only them.

\paragraph{Grids and centering.} The tables of Secs.~\ref{sec:scan} and \ref{sec:osc} were computed on grids with an even number of sites, on which the SLAC derivative keeps a Nyquist mode; it is removed by the band restriction above. With an odd number of sites there is no Nyquist mode, and the wave can be centered either on a site or on a bond; both are stationary by the reflection symmetry of the periodic grid. A continuum eigenvalue does not depend on the centering, whereas the pair into which the lattice splits the translation mode, of Peierls--Nabarro type, is real for one centering and imaginary for the other, and shrinks rapidly with $a$. For the narrow waves at $q=1.1$ this pair is not small at $a=0.05$: at $\kappa=1.9$, $\omega=0.05$, where $dQ/d\omega<0$, the site-centered wave has a real pair $0.633$ at $a=0.05$ and $0.013$ at $a=0.025$, and none at $a=0.0125$, while the bond-centered wave has none at any spacing. We have therefore recomputed the $q=1.1$ entries of Table~\ref{tab:scan} and eleven points of Table~\ref{tab:osc} densely on odd grids, for both centerings (Secs.~\ref{sec:scan} and \ref{sec:osc}).

\begin{table}[t]
\caption{Residual $\|F\|_\infty$ of the continuum profile in the lattice stationary equation ($m=g=1$). The naive residual is $O(a^2)$, the Wilson residual $O(a)$, the SLAC residual at the level of the spectral truncation. The Newton refinement reduces all of these to below $10^{-11}$ before linearization.}
\label{tab:residuals}
\begin{ruledtabular}
\begin{tabular}{cccc ccc}
$\kappa$ & $q$ & $\omega$ & $a$ & naive & Wilson & SLAC\\
\hline
1   & 3   & 0.7 & 0.1  & $2.1\times10^{-3}$ & $3.9\times10^{-2}$ & $5.3\times10^{-6}$\\
1   & 3   & 0.7 & 0.05 & $5.3\times10^{-4}$ & $2.0\times10^{-2}$ & $1.1\times10^{-5}$\\
1.9 & 1.1 & 0.5 & 0.1  & $7.4\times10^{-1}$ & $2.1$ & $1.4\times10^{-1}$\\
1.9 & 1.1 & 0.5 & 0.05 & $3.1\times10^{-1}$ & $1.4$ & $3.7\times10^{-3}$\\
\end{tabular}
\end{ruledtabular}
\end{table}

\section{Results}
\label{sec:results}

\subsection{Four schemes at one point}

Figure~\ref{fig:spectra} shows the spectrum of $J$ for the four derivatives at $\kappa=1$, $q=3$, $\omega=0.7$ ($m=g=1$, $a=0.1$, $L=40$), the parameters of Fig.~1 of Ref.~\cite{Khare2026cABS}. Wilson and SLAC agree: a four-dimensional kernel, a discrete imaginary pair at $\pm0.299i$ (Wilson) and $\pm0.300i$ (SLAC) below the continuum edge $m-\omega=0.3$, and no eigenvalue with ${\rm Re}\,\lambda>10^{-3}$. The naive derivative gives the same kernel and the same physical modes, plus two real eigenvalues, $\lambda=0.334$ and $\lambda=0.098$, whose eigenvectors carry $99.99\%$ of their Fourier power at $|k|>\pi/2a$ while being spatially localized on the soliton (Fig.~\ref{fig:doubler}). The CDF derivative, for any single disorder realization at $\sigma=0.05$, gives a spectrum with no exact zero modes and hundreds of eigenvalues with ${\rm Re}\,\lambda$ of order one; the Newton iteration does not converge, because the non-Hermitian stationary equation no longer has the continuum profile in its basin.

\begin{figure*}[t]
\includegraphics[width=\textwidth]{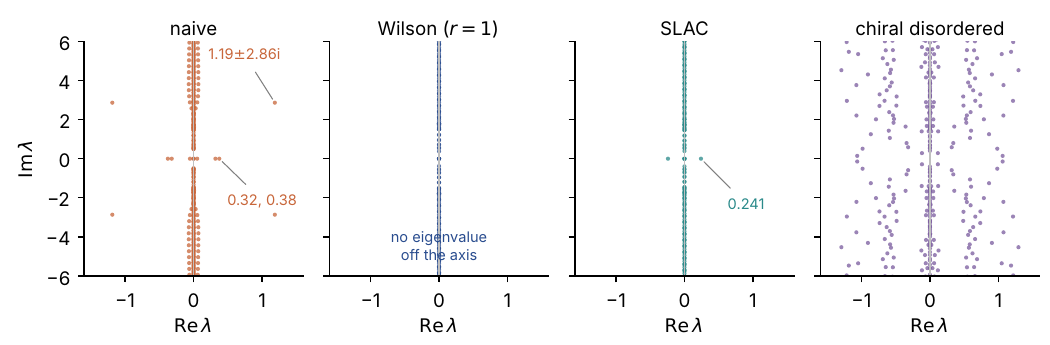}
\caption{The four lattice derivatives at $\kappa=1.3$, $q=1.1$, $\omega=0.5$, $a=0.05$, $L=20$, a point with a physical real eigenvalue ($0.241$, SLAC). The naive derivative adds a doubler quartet and two real doubler eigenvalues; the Wilson derivative at $r=1$ loses the physical eigenvalue; the chiral disordered derivative is non-Hermitian throughout. Only the physical band $|{\rm Im}\,\lambda|<\pi/2a$ is shown.}
\label{fig:spectra_q11}
\end{figure*}

\begin{figure*}[t]
\includegraphics[width=\textwidth]{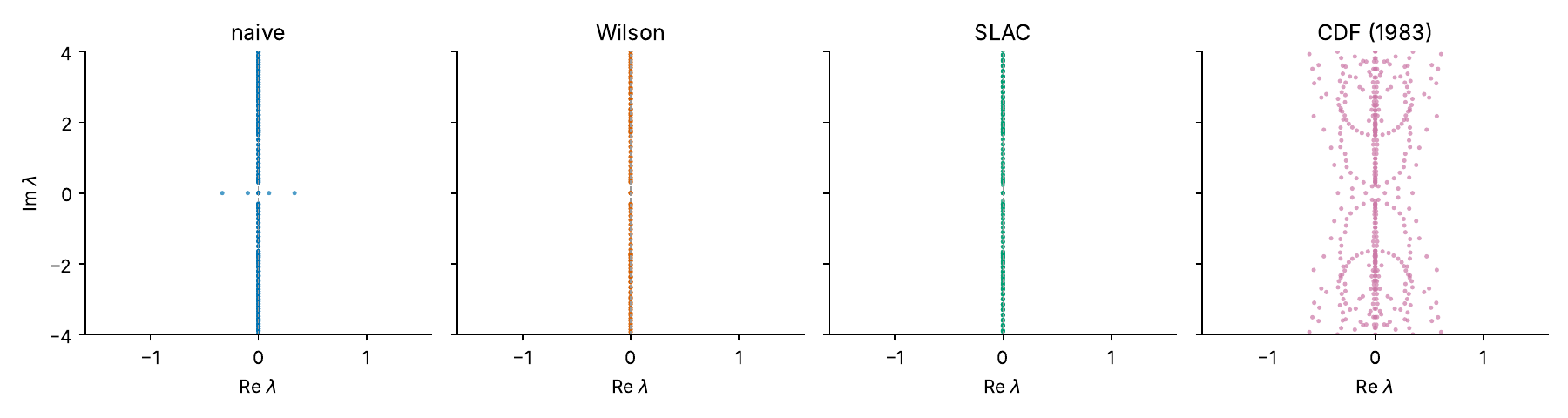}
\caption{Spectrum of the linearized operator $J$ at $\kappa=1$, $q=3$, $\omega=0.7$, $a=0.1$, $L=40$ for the four lattice derivatives. Wilson and SLAC have no eigenvalue off the imaginary axis beyond round-off; the naive derivative adds two real doubler eigenvalues; the chiral disordered derivative is non-Hermitian throughout.}
\label{fig:spectra}
\end{figure*}

\begin{figure}[t]
\includegraphics[width=\columnwidth]{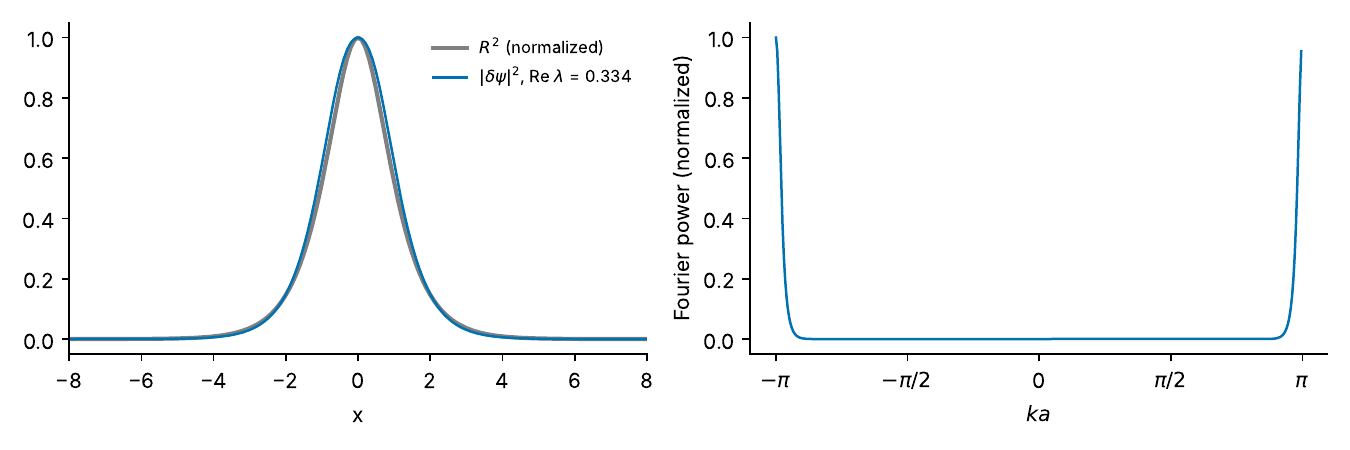}
\caption{The most unstable naive mode ($\lambda=0.334$ at $\kappa=1$, $q=3$, $\omega=0.7$, the point of Fig.~\ref{fig:spectra}): its density is localized on the solitary wave (left) while its Fourier power sits entirely at $|ka|>\pi/2$ (right). It is a bound state of the doubler species in the soliton background.}
\label{fig:doubler}
\end{figure}

Figure~\ref{fig:spectra_q11} repeats the comparison at a point where the physical spectrum is not empty: $\kappa=1.3$, $q=1.1$, $\omega=0.5$ ($a=0.05$, $L=20$), where SLAC gives a real eigenvalue $0.2409$ at both $a=0.05$ and $a=0.025$ (Sec.~\ref{sec:scan}). The naive derivative returns a doubler quartet $1.19\pm2.86i$ with a growth rate five times the physical one and a pair of real doubler eigenvalues at $0.32$ and $0.38$ beside a displaced copy of the physical one; the Wilson derivative at $r=1$ returns no eigenvalue off the axis at all, its $O(a)$ mass term having pushed the physical eigenvalue through zero (Sec.~\ref{sec:scan}); and the chiral disordered derivative is as before. At $q$ near $1$, where the solitary waves are large and narrow, the three spurious signatures are not small corrections to the physical spectrum but of the same size or larger, in both directions.

\subsection{Signature 1: the doubler sector is a definite, wrong problem}

The naive doubler eigenvalues do not move with the lattice spacing: $\lambda=0.3339,\,0.0983$ at $a=0.1$, $0.3329,\,0.0974$ at $a=0.05$ and $0.3327,\,0.0972$ at $a=0.025$, converging as $O(a^2)$ to finite limits. They are therefore not a discretization error that refinement removes. Their origin is the following. The staggering $\psi_j\to(-1)^j\psi_j$ maps $D_s\to-D_s$ and leaves the potential $DN[\psi_0(x)]$ unchanged, so the doubler sector of the naive operator is the continuum operator with $\partial_x\to-\partial_x$ in the background $\psi_0(x)$; reflecting $x\to-x$ restores the sign of the derivative and turns the background into $\psi_0(-x)=R(\cos\theta,-\sin\theta)$. The profile $\psi_0(-x)$ is not a stationary solution of the field equation (the parity operation that maps solutions to solutions is $\psi(x)\to\sigma_3\psi(-x)$, under which $\psi_0$ is even). The doubler sector is thus the continuum stability operator evaluated at a non-solution, and its spectrum is whatever that operator has. We checked this directly: linearizing with the SLAC derivative about $\psi_0(-x)$ gives real eigenvalues $0.3326$ and $0.0971$, the naive doubler values up to $O(a^2)$. This identifies the spurious eigenvalues of naive time-evolution codes for the NLDE as bound states of the doubler species in the soliton background, with a growth rate of order the soliton's own frequency scale; they are not removed by refining the grid and they are removed entirely by a mass-channel (Wilson) term or a doubler-free (SLAC) derivative.

\subsection{Signature 2: non-Hermiticity}

The CDF spectrum at $\kappa=1$, $q=3$, $\omega=0.7$ has ${\rm Re}\,\lambda$ up to $1.4$ with Fourier weight spread over the whole zone, and no kernel. This is not an instability of the solitary wave. It is the statement of Ref.~\cite{Jacobs2026CDF} read in real time: structure in the $\gamma_\mu$ channel lifts the doublers only through a complex self-energy, and a complex self-energy in a real-time problem is a complex frequency. The stability spectrum is a chirality-blind observable in the sense of that reference (it depends on $|{\rm Re}\,\lambda|$, not on the chirality of the modes), so the CDF operator's exact chiral symmetry buys nothing here and its non-Hermiticity costs everything. The practical conclusion is the one a lattice practitioner would draw for any spectral observable: the doublers must be lifted in the mass channel.

\subsection{Signature 3: finite-volume Krein bubbles, and the box-size sweep}
\label{sec:krein}

With Wilson or SLAC derivatives a third feature remains: complex quartets with small real parts, located in the frequency range where the two continuum branches $\pm(E_k-\omega)$ and $\pm(E_k+\omega)$ overlap, $|{\rm Im}\,\lambda|>m+\omega$. These are collisions of discrete box modes of opposite Krein signature from the two branches, a known feature of the NLDE spectrum whose infinite-volume limit is a dense set of embedded eigenvalues; on a finite box they produce ${\rm Re}\,\lambda\propto1/L$. To make sure that no physical quartet hides among them, we computed, at every spectrally stable point of Table~\ref{tab:scan}, the largest real part of any eigenvalue in the physical band $|{\rm Im}\,\lambda|<\pi/2a$ outside the kernel, at box sizes $L$ and $2L$ (Table~\ref{tab:sweep}). At every point the result is one of two things: a spectrum clean to round-off at both sizes, or a largest real part below $0.05$ that falls by a factor near two when $L$ is doubled, or jumps between unrelated modes at the $10^{-3}$ level. The $1/L$ ratios are unchanged at half the spacing. No $L$-independent real part is present at any point of the scan.

The two marks that distinguish a Krein bubble from an instability are therefore that it is complex and that it scales with $L$. The second mark is the one that matters, because the oscillatory instability of Sec.~\ref{sec:osc} is also complex, and on boxes of $L\le40$ it is indistinguishable from a bubble: its real part there decreases with $L$ too, only more slowly, and settles to a constant only from $L=80$ on.

\subsection{The physical spectrum across the $(\kappa,q,\omega)$ plane}
\label{sec:scan}

\begin{table*}[t]
\caption{Largest real eigenvalue of the physical sector (SLAC derivative; the local derivative Eq.~\eqref{eq:wilson3} agrees at the four points marked $^\dagger$) together with the charge $Q$, the ratio $E/Q$ and the slopes $dQ/d\omega$ and $d(E/Q)/d\omega$ from Eqs.~(28)--(42) of Ref.~\cite{Khare2026cABS}. $m=g=1$; $a=0.05$ and $L=20$ for $q=1.1$, $a=0.1$ and $L=40$ otherwise ($L=60$ at $\omega=0.9$, $L=80$ and $100$ at $\omega=0.97$ and $0.98$). ``Stable'' means spectrally stable after the sweep of Table~\ref{tab:sweep}. A real unstable eigenvalue is present at every point with $dQ/d\omega>0$ and at no point with $dQ/d\omega<0$. The entries at $q=1.1$, $\kappa\ge1.3$ were recomputed on odd grids for site- and bond-centered waves ($L=20$ at $a=0.05$, $0.025$ and $0.0125$, and $L=40$ at $a=0.025$): they agree with the values listed to the digits shown, both centerings alike, except at $\kappa=1.9$, $\omega=0.1$, where the value at $a=0.05$ is $0.700$ and the converged one $0.756^*$; at $\kappa=1.5$, $\omega=0.97$ a real pair $0.020$ present at $L=20$ is absent at $L=40$, and at $\omega=0.9$ and $0.93$ the values at $L=40$ are those listed ($0.086$, $0.039$; $0.089$ and $0.050$ at $L=20$).}
\label{tab:scan}
\begin{ruledtabular}
\begin{tabular}{ccc cccc cc}
$\kappa$ & $q$ & $\omega$ & $Q$ & $E/Q$ & $dQ/d\omega$ & $d(E/Q)/d\omega$ & $\max{\rm Re}\,\lambda$ (real) & verdict\\
\hline
0.5 & 1.1 & 0.5 & 71.85 & 0.7348 & $-157.0$ & $+0.513$ & 0 & stable\\
0.5 & 3   & 0.3 & 4.907 & 0.5890 & $-9.841$ & $+0.580$ & 0 & stable\\
0.5 & 3   & 0.7 & 1.469 & 0.8221 & $-7.065$ & $+0.587$ & 0 & stable\\
0.5 & 10  & 0.9 & 0.165 & 0.9400 & $-2.479$ & $+0.600$ & 0 & stable\\
0.75& 1.1 & 0.5 & 18.63 & 0.8335 & $-16.93$ & $+0.303$ & 0 & stable\\
0.75& 10  & 0.5 & 2.173 & 0.7719 & $-3.677$ & $+0.460$ & 0 & stable\\
1   & 1.1 & 0.5 & 9.276 & 0.9155 & $-2.989$ & $+0.134$ & 0 & stable\\
1   & 3   & 0.3 & 3.232 & 0.7790 & $-2.161$ & $+0.320$ & 0 & stable\\
1   & 3   & 0.7 & 2.194 & 0.9041 & $-3.347$ & $+0.311$ & 0 & stable\\
1   & 3   & 0.9 & 1.311 & 0.9673 & $-6.285$ & $+0.322$ & 0 & stable\\
1   & 10  & 0.5 & 2.255 & 0.8308 & $-2.369$ & $+0.347$ & 0 & stable\\
1.3 & 1.1 & 0.3 & 5.685 & 0.9942 & $-0.067$ & $+0.008$ & 0 & stable\\
1.3 & 1.1 & 0.5$^\dagger$ & 5.695 & 0.9932 & $+0.168$ & $-0.015$ & 0.241 & unstable\\
1.3 & 1.1 & 0.9$^\dagger$ & 5.697 & 0.9902 & $-2.404$ & $+0.038$ & 0 & stable\\
1.5 & 1.1 & 0.9 & 5.236 & 0.9986 & $+2.641$ & $-0.050$ & 0.086 & unstable\\
1.5 & 1.1 & 0.93& 5.308 & 0.9974 & $+1.901$ & $-0.024$ & 0.039 & unstable\\
1.5 & 1.1 & 0.97& 5.273 & 0.9975 & $-7.175$ & $+0.037$ & 0 & stable\\
1.9 & 1.1 & 0.1 & 3.242 & 1.1402 & $+0.059$ & $-0.019$ & 0.756$^*$ & unstable\\
1.9 & 1.1 & 0.5 & 3.432 & 1.0974 & $+1.045$ & $-0.182$ & 1.316 & unstable\\
1.9 & 1.1 & 0.9 & 4.606 & 1.0124 & $+7.879$ & $-0.192$ & 0.242 & unstable\\
2.2 & 10  & 0.2 & 2.137 & 0.9907 & $-0.287$ & $+0.106$ & 0 & stable\\
2.2 & 10  & 0.4$^\dagger$ & 2.092 & 1.0059 & $-0.167$ & $+0.048$ & 0 & stable\\
2.2 & 10  & 0.8$^\dagger$ & 2.095 & 1.0080 & $+0.296$ & $-0.029$ & 0.127 & unstable\\
2.4 & 10  & 0.5 & 2.042 & 1.0290 & $+0.036$ & $-0.009$ & 0.163 & unstable\\
\end{tabular}
\end{ruledtabular}
\end{table*}

\begin{table}[t]
\caption{Box-size sweep at the spectrally stable points of Table~\ref{tab:scan} (SLAC; $a$ as in Table~\ref{tab:scan}; physical band $|{\rm Im}\,\lambda|<\pi/2a$, kernel excluded): the largest real part of any eigenvalue at $L$ and at $2L$, and their ratio. A finite-volume Krein collision gives a ratio near $2$; a physical quartet would give a ratio near $1$.}
\label{tab:sweep}
\begin{ruledtabular}
\begin{tabular}{ccc cc cc c}
$\kappa$ & $q$ & $\omega$ & $L$ & $\max{\rm Re}\,\lambda$ & $2L$ & $\max{\rm Re}\,\lambda$ & ratio\\
\hline
1   & 3   & 0.3 & 40 & $1.2\times10^{-3}$ & 80 & $0.8\times10^{-3}$ & 1.4\\
1   & 3   & 0.7 & 40 & $1.8\times10^{-4}$ & 80 & $1.3\times10^{-4}$ & 1.5\\
1   & 3   & 0.9 & 60 & $<10^{-13}$ & 120 & $<10^{-13}$ & \\
1.3 & 1.1 & 0.3 & 20 & $4.2\times10^{-2}$ & 40 & $1.9\times10^{-2}$ & 2.3\\
1.3 & 1.1 & 0.9 & 40 & $<10^{-13}$ & 80 & $4.6\times10^{-5}$ & \\
2.2 & 10  & 0.2 & 40 & $2.0\times10^{-2}$ & 80 & $1.0\times10^{-2}$ & 2.0\\
2.2 & 10  & 0.4 & 40 & $1.4\times10^{-2}$ & 80 & $0.76\times10^{-2}$ & 1.9\\
2.2 & 10  & 0.6 & 40 & $0.91\times10^{-2}$ & 80 & $0.48\times10^{-2}$ & 1.9\\
0.5 & 3   & 0.3 & 40 & $1.6\times10^{-3}$ & 80 & $1.3\times10^{-3}$ & 1.2\\
0.5 & 10  & 0.9 & 60 & $<10^{-13}$ & 120 & $<10^{-13}$ & \\
1.5 & 1.1 & 0.97 & 80 & $<10^{-13}$ & 160 & $<10^{-13}$ & \\
\end{tabular}
\end{ruledtabular}
\end{table}

Table~\ref{tab:scan} collects the physical spectrum at twenty-four points chosen to straddle the features of Figs.~3--8 of Ref.~\cite{Khare2026cABS}: the monotone curves at $\kappa\le1$, the inverted-S curves at $q=1.1$, and the curves with an interior maximum at $q=10$, $\kappa>2$. Figure~\ref{fig:map} places them on the map of the sign of $dQ/d\omega$ computed from the closed-form $Q(\omega)$. Four statements hold at every point.

\begin{figure}[t]
\includegraphics[width=0.9\columnwidth]{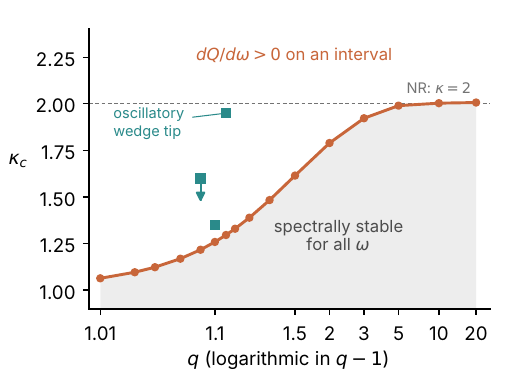}
\caption{The threshold $\kappa_c(q)$ below which $dQ/d\omega<0$ for every $\omega$, from the closed-form $Q(\omega)$ of Ref.~\cite{Khare2026cABS}; the shaded region carries no real instability at any $0<\omega<m$, and is spectrally stable except at small $\kappa$ and small $\omega$ (Sec.~\ref{sec:smallk}). The dashed line is the non-relativistic bound $\kappa=2$, reached at $q=7$; the thin curve is the expansion of Eq.~\eqref{eq:kappac} through order $\epsilon$, $\epsilon=(q-1)/q$. Squares mark the lowest $\kappa$ at which the oscillatory instability of Sec.~\ref{sec:osc} was found at $q=1.075$ (an upper bound: the lowest value probed), $1.1$ and $1.125$; it lies above $\kappa_c$ throughout.}
\label{fig:kappac}
\end{figure}

\begin{figure*}[t]
\includegraphics[width=\textwidth]{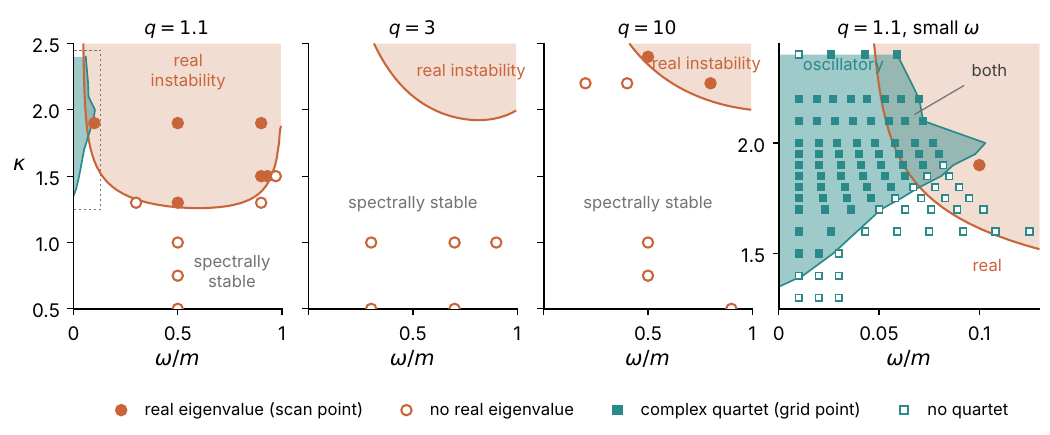}
\caption{Stability map at $q=1.1$, $3$ and $10$. The orange region is $dQ/d\omega>0$ from the closed-form $Q(\omega)$ of Ref.~\cite{Khare2026cABS}, where a real unstable eigenvalue is predicted; its boundary is the curve $dQ/d\omega=0$. Circles are the points of Table~\ref{tab:scan}, filled where a real eigenvalue was found. The teal region at $q=1.1$ (dotted rectangle, enlarged in the right panel) is the oscillatory instability of Sec.~\ref{sec:osc}; its edge is interpolated between the last grid point at which the quartet was found and the first at which it was not. Squares are the grid points of Table~\ref{tab:osc}, filled where the quartet was found. Where the two regions overlap, both instabilities are present. The small-$\kappa$ instabilities of Sec.~\ref{sec:smallk}, at $\kappa\le0.3$ and $\omega\lesssim0.05$, are not drawn. For $\kappa\ge2.1$ the quartet was found at every grid point up to the fold and the region is drawn only as far as it was probed.}
\label{fig:map}
\end{figure*}

(i) At $\kappa\le1$ there is no real eigenvalue for any $q$ and $\omega$ tested (and, by the sweep, no eigenvalue off the axis at these points, all of which lie at $\omega\ge0.3$), in agreement with the sign condition ($dQ/d\omega<0$ throughout, so no real eigenvalue is expected if the condition is the criterion, which is here a numerical statement, not a theorem) and with the non-relativistic V--K and Derrick analysis of Ref.~\cite{Khare2026cABS}. The conclusions of that analysis therefore extend to $0<\kappa<1$, a range not covered by its figures. The range extends above $\kappa=1$ as well. The first interval of $dQ/d\omega>0$ appears, from the closed-form $Q(\omega)$, at a threshold $\kappa_c(q)$ shown in Fig.~\ref{fig:kappac}: $1.063$ at $q=1.01$, $1.169$ at $1.05$, $1.259$ at $1.1$, $1.389$ at $1.2$, $1.615$ at $1.5$, $1.790$ at $2$, $1.923$ at $3$, $1.990$ at $5$, and exactly $2$ for $q\ge7$. It tends to $1$ as $q\to1$ (Sec.~\ref{sec:kappac}). For $q<7$ the fold is born in the interior of the range, at $\omega^*$ rising from $m/2$ at $q\to1$ to $0.92\,m$ at $q=5$; for $q\ge7$ it is born at the edge $\omega\to m$, which is the non-relativistic instability of Ref.~\cite{Khare2026cABS} for $\kappa>2$, and the threshold is the non-relativistic one. The value $7$ is exact: at $\kappa=2$ and $\omega=m-x$ the charge is $Q=\frac{\sqrt3\pi}{2\sqrt{2\epsilon}}\big[1+x\big(\tfrac78-\tfrac{3}{4\epsilon}\big)\big]+O(x^2)$, $\epsilon=(q-1)/q$, so that the slope at the edge is negative exactly when $\epsilon>6/7$, i.e.\ $q>7$, while for any $\kappa>2$ it is positive, since $Q\propto(m-\omega)^{1/\kappa-1/2}$ there. Below $\kappa_c$ there is no real instability at any $\omega$. We confirmed this at $\kappa=1.05$ ($\omega=0.1$, $0.5$, $0.9$) and at $\kappa=1.2$, $\omega=0.45$, where the slope is closest to zero, and the onset at $\kappa=1.3$, $\omega=0.68$, where the real eigenvalue is $0.160$. The oscillatory wedge of Sec.~\ref{sec:osc} lies above $\kappa_c$ wherever it exists (its tip is at $\kappa\approx1.35$ at $q=1.1$, against $\kappa_c=1.259$). Below $\kappa_c$ the waves are spectrally stable except at small $\kappa$ and small $\omega$, where weak oscillatory instabilities are present at every $q$ (Sec.~\ref{sec:smallk}). Two corollaries. First, below $\kappa_c$ every solitary wave is bound: $dQ/d\omega<0$ for all $\omega$ makes $E/Q$ strictly increasing in $\omega$, by Eq.~\eqref{eq:identity}, and $E/Q\to m$ as $\omega\to m$ (where $S/Q\to0$ for $\kappa<2$), so $E/Q<m$ for every solitary wave with $\kappa<\kappa_c(q)$, at every $q$; but the small-$\kappa$ instabilities sit in bound waves, so binding does not imply stability there, and above $\kappa_c$ both $E/Q>m$ and instability occur. Second, since $\kappa_c=2$ for $q\ge7$ and the cABS model tends to the pure VV model as $q\to\infty$, the VV solitary waves with $\omega>0$ carry no real instability for $0<\kappa<2$, the real instability being confined to $\kappa>2$ near $\omega=m$. We checked this at $q=10^6$: at $\kappa=1.5$, $1.9$ and $1.99$ ($\omega=0.3$, $0.7$, $0.9$) the SLAC spectrum has no real eigenvalue and only Krein bubbles whose real parts halve from $L$ to $2L$, while at $\kappa=2.2$, $\omega=0.95$ a real eigenvalue $0.0399$ is present at $L=80$ and $160$ alike. The VV waves are not stable everywhere below $\kappa=2$, however: like the cABS waves of Sec.~\ref{sec:smallk}, they carry a weak oscillatory instability inside the gap at small $\kappa$ and small $\omega$, for $0.075\le\kappa\le0.35$ and $\omega\le0.05$ \cite{JacobsKhareCooperVV}. The SS (Soler) and VV models are treated with the same method in Refs.~\cite{JacobsKhareCooperSS,JacobsKhareCooperVV}.

\begin{figure}[t]
\includegraphics[width=\columnwidth]{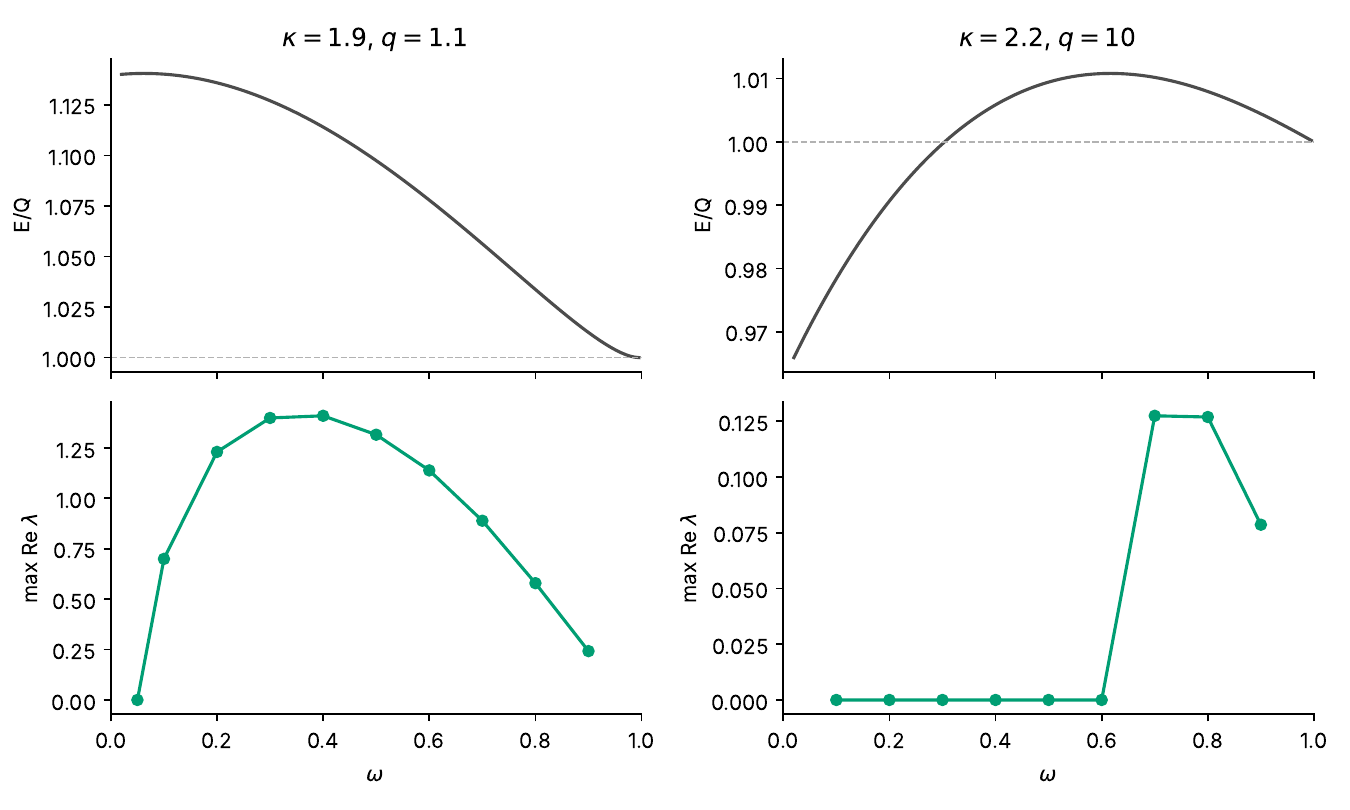}
\caption{Top: $E/Q$ versus $\omega$ along the cuts $\kappa=1.9$, $q=1.1$ (left) and $\kappa=2.2$, $q=10$ (right). Bottom: the largest real eigenvalue of the physical sector along the same cuts (SLAC). The real instability is present where $E/Q$ decreases, i.e.\ where $dQ/d\omega>0$. The oscillatory instability at $\omega<0.09$ on the left cut (Sec.~\ref{sec:osc}) is not shown here.}
\label{fig:growth}
\end{figure}

(ii) A real positive eigenvalue is present at every point with $dQ/d\omega>0$, equivalently (by Eq.~\eqref{eq:identity}) at every point where $E/Q$ decreases with $\omega$, and at no point where $dQ/d\omega<0$. This is the surmise of Ref.~\cite{Khare2026cABS}, now verified at the level of the spectrum, and it is the V--K sign condition. For the Soler (SS) model Berkolaiko, Comech and Sukhtayev proved that $dQ/d\omega>0$ implies a real unstable eigenvalue \cite{Berkolaiko2015} (and Comech proved the instability for $\kappa>2$ near $\omega=m$ by perturbation from the non-relativistic limit \cite{Comech2012}); no such theorem exists for the VV$-$SS interaction of the cABS model, and the statement here is numerical, holding at every one of the $31$ points tested at $q=1.05$, $1.1$, $3$ and $10$.
The growth rate tracks the slope: along the cut $\kappa=1.9$, $q=1.1$, where $E/Q$ has a shallow maximum at $\omega=0.062$ and then decreases down to its minimum at $\omega\simeq0.996$ (Figs.~4 and 5 of Ref.~\cite{Khare2026cABS}), the real eigenvalue rises from $0.76$ at $\omega=0.1$ to $1.41$ at $\omega=0.4$ and falls to $0.24$ at $\omega=0.9$ (Fig.~\ref{fig:growth}); along $\kappa=2.2$, $q=10$ it is absent for $\omega\le0.6$, below the maximum of $E/Q$, and present from $\omega=0.7$ on. It switches off where the slope does: at $\kappa=1.5$, $q=1.1$, where $E/Q$ has its minimum at $\omega=0.949$, the eigenvalue is $0.086$ at $\omega=0.9$, $0.039$ at $0.93$, and absent at $0.97$ and $0.98$.

(iii) The real eigenvalue is not the only instability. At $q=1.1$ and small $\omega$, on the side of the fold where $dQ/d\omega<0$, there is a complex quartet; it is the subject of Sec.~\ref{sec:osc}. ``Stable'' in Table~\ref{tab:scan} refers to the points listed, all of which lie outside that region and outside the small-$\kappa$ region of Sec.~\ref{sec:smallk}.

(iv) $E/Q<1$ is not a stability criterion in either direction. At $\kappa=1.3$, $q=1.1$, $\omega=0.5$ the solitary wave has $E/Q=0.993<1$, is a bound state in the sense of Ref.~\cite{Khare2026cABS}, and is linearly unstable with $\lambda=0.241$. At $\kappa=2.2$, $q=10$, $\omega=0.4$ it has $E/Q=1.006>1$, is not a bound state, and is spectrally stable. What decides is the slope of $Q(\omega)$, and, at $q=1.1$, the oscillatory mode.

The scan points of Table~\ref{tab:scan} are samples of intervals, and the intervals can be written down. The real instability occupies the set where $dQ/d\omega>0$, which is computable from the closed-form $Q(\omega)$, and the oscillatory one occupies the wedge of Sec.~\ref{sec:osc}; Table~\ref{tab:intervals} lists both at $q=1.1$. The three entries at $\kappa=1.3$ in Table~\ref{tab:scan} fall at $0.3$, $0.5$ and $0.9$ around the interval $(0.356,0.807)$; the three at $\kappa=1.5$ fall at $0.9$ and $0.93$ inside $(0.139,0.949)$ and at $0.97$ outside it; the three at $\kappa=1.9$ all fall inside $(0.062,0.996)$, and the only spectrally stable solitary waves at $\kappa=1.9$, $q=1.1$ are those with $0.996<\omega<1$. For $\kappa\le1$ there is no real interval at all: $dQ/d\omega<0$ for every $\omega$ at every $q$, and the spectrum at the scan points confirms it; the only instability below $\kappa_c$ is the small-$\kappa$ one of Sec.~\ref{sec:smallk}. Table~\ref{tab:intervals_q} gives the same intervals at the neighboring values of $q$: as $q\to1$ the real interval widens toward both ends, and at $q=1.01$ what remains stable at $\kappa=1.9$ is $0.9996<\omega<1$.

\begin{table}[t]
\caption{Stability intervals in $\omega/m$ at $q=1.1$. ``Real'': $dQ/d\omega>0$ from the closed-form $Q(\omega)$ of Ref.~\cite{Khare2026cABS}, where a real unstable eigenvalue is present. ``Oscillatory'': the wedge of Table~\ref{tab:osc}, with its upper edge interpolated between grid points ($\ge$ means the last grid point probed; the wedge continues past the fold). ``Spectrally stable'': the complement, within the resolution of the scan. The real instability first appears at $\kappa_c=1.259$. $^a$Embedded oscillatory instability of Sec.~\ref{sec:smallk}, on a grid spaced by $0.0025$; at $\kappa=0.05$ it occupies two bands, $0.0025$--$0.0075$ and $0.015$--$0.0175$. At $\kappa=0.2$ there is none for $\omega\le0.06$, and at $\kappa=0.3$ to $1.2$ none for $\omega\le0.1$; above these frequencies the entries rest on the closed-form $Q(\omega)$ and on the scan points of Table~\ref{tab:scan}.}
\label{tab:intervals}
\footnotesize\setlength{\tabcolsep}{2pt}
\begin{ruledtabular}
\begin{tabular}{c lll}
$\kappa$ & real & oscillatory & spectrally stable\\
\hline
$0.05$ & none & $\le0.0175^a$ & the rest\\
$0.1$ & none & $0.0075$--$0.025^a$ & the rest\\
$0.2$ to $1.2$ & none & none & $(0,1)$\\
1.3 & $(0.356,0.807)$ & none & $(0,0.356)\cup(0.807,1)$\\
1.5 & $(0.139,0.949)$ & $(0,0.027)$ & $(0.027,0.139)\cup(0.949,1)$\\
1.7 & $(0.083,0.982)$ & $(0,0.051)$ & $(0.051,0.083)\cup(0.982,1)$\\
1.9 & $(0.062,0.996)$ & $(0,0.087)$ & $(0.996,1)$\\
2.0 & $(0.057,1)$ & $(0,0.103)$ & none\\
2.2 & $(0.051,1)$ & $(0,\ge0.070)$ & none\\
2.4 & $(0.048,1)$ & $(0,\ge0.059)$ & none\\
\end{tabular}
\end{ruledtabular}
\end{table}

\begin{table}[t]
\caption{As Table~\ref{tab:intervals}, at the other values of $q$ near $1$, for $\kappa=1.3$, $1.5$ and $1.9$. The real intervals are from the closed-form $Q(\omega)$; the oscillatory column states what was probed (Table~\ref{tab:qwindow}): ``none'' means no quartet at any probed $\omega$ below the fold, ``--'' means not probed at this $\kappa$ (at $q=1.125$ the nearest probed values, $\kappa=1.6$ and $1.8$, showed none). At $q=1.05$ and $1.01$ the real instability covers the wedge.}
\label{tab:intervals_q}
\vspace{0.1cm}
\footnotesize\setlength{\tabcolsep}{3pt}

\begin{ruledtabular}
\begin{tabular}{c c lll}
$q$ & $\kappa$ & real & oscillatory & spectrally stable\\
\hline
1.01  & 1.3 & $(0,0.986)$ & -- & $(0.986,1)$\\
      & 1.5 & $(0,0.9954)$ & -- & $(0.9954,1)$\\
      & 1.9 & $(0,0.9996)$ & -- & $(0.9996,1)$\\
1.05  & 1.3 & $(0.090,0.924)$ & -- & $(0,0.090)\cup(0.924,1)$\\
      & 1.5 & $(0,0.976)$ & -- & $(0.976,1)$\\
      & 1.9 & $(0,0.998)$ & inside real & $(0.998,1)$\\
1.075 & 1.3 & $(0.226,0.874)$ & -- & $(0,0.226)\cup(0.874,1)$\footnotemark[1]\\
      & 1.5 & $(0.073,0.963)$ & -- & $(0.073,w)\cup(0.963,1)$\footnotemark[2]\\
      & 1.9 & $(0.024,0.997)$ & $(0,\ge0.02)$ & $(0.997,1)$\\
1.125 & 1.3 & $(0.536,0.678)$ & -- & $(0,0.536)\cup(0.678,1)$\\
      & 1.5 & $(0.194,0.935)$ & -- & $(0,0.194)\cup(0.935,1)$\\
      & 1.9 & $(0.093,0.995)$ & none & $(0,0.093)\cup(0.995,1)$\\
1.15  & 1.3 & none & -- & $(0,1)$\\
      & 1.5 & $(0.244,0.919)$ & -- & $(0,0.244)\cup(0.919,1)$\\
      & 1.9 & $(0.119,0.994)$ & none & $(0,0.119)\cup(0.994,1)$\\
1.2   & 1.3 & none & -- & $(0,1)$\\
      & 1.5 & $(0.337,0.882)$ & -- & $(0,0.337)\cup(0.882,1)$\\
      & 1.9 & $(0.163,0.992)$ & none & $(0,0.163)\cup(0.992,1)$\\
\end{tabular}
\end{ruledtabular}
\footnotetext[1]{Less any wedge.}
\footnotetext[2]{From $0.073$ down to the wedge boundary $w$.}
\end{table}

The convergence of the real eigenvalue is shown in Table~\ref{tab:conv} at the most unstable point, $\kappa=1.9$, $q=1.1$, $\omega=0.5$, where the solitary wave is narrow ($\kappa\beta\simeq1.65$) and large ($R^2_{\max}\simeq4.3$): SLAC is converged at four digits by $a=0.05$, and Wilson converges linearly in $a$ toward the same value, as its $O(a)$ mass term requires. The $O(a)$ error of the standard Wilson term is not innocuous for small eigenvalues at $q=1.1$: at $\kappa=1.3$, $q=1.1$, $\omega=0.5$ the SLAC eigenvalue $0.241$ is absent from the $r=1$ Wilson spectrum at $a=0.025$ and $a=0.0125$, while $r=0.1$ gives $0.229$ and the $O(a^3)$ term \eqref{eq:wilson3} gives $0.204$ at $a=0.025$ and $0.240$ at $a=0.0125$. A mass-channel lifting of the doublers should be as high-order in $a$ as the problem allows, and the four points marked in Table~\ref{tab:scan} were confirmed with Eq.~\eqref{eq:wilson3}.

\begin{table}[t]
\caption{Convergence of the real unstable eigenvalue at $\kappa=1.9$, $q=1.1$, $\omega=0.5$, $L=20$. The number of numerically zero eigenvalues reaches the symmetry value 4 once the kernel is resolved.}
\label{tab:conv}
\begin{ruledtabular}
\begin{tabular}{c cc}
$a$ & SLAC & Wilson ($r=1$)\\
\hline
0.05   & 1.3155 & 0.9361\\
0.025  & 1.3156 & 1.0812\\
0.0125 & 1.3156 & 1.1830\\
\end{tabular}
\end{ruledtabular}
\end{table}

\subsection{The sign condition and the non-relativistic limit}
\label{sec:nr}

Reference~\cite{Khare2026cABS} proved, in the non-relativistic (NR) reduction, that the solitary waves are stable for $\kappa<2+\delta$, $\delta=(m-\omega)/\omega$: for fixed $\kappa<2$, stable for $\omega$ close enough to $m$. At first sight this conflicts with the real instability found along the falling leg of the inverted S at $q=1.1$ for $\kappa=1.5$ and $1.9$ up to $\omega=0.93$ and $0.9$. There is no conflict. The falling leg ends at the minimum of $E/Q$, which is where $dQ/d\omega$ changes sign, and above it the curve rises again to $\omega=m$; the NR proof covers that final leg. Its width is what the NR expansion cannot give: the leading term of eq.~(67) of Ref.~\cite{Khare2026cABS} places the sign change at $\omega=m/(\kappa-1)$, outside the physical range for $\kappa<2$, and the terms it drops move it inside. Table~\ref{tab:nr} lists the exact position of the minimum at $q=1.1$ against the NR estimate; both tend to $m$ as $\kappa\to2$, which is the content of $\kappa<2+\delta$. The spectrum agrees: at $\kappa=1.5$ the real eigenvalue is present at $\omega=0.9$ and $0.93$ and absent at $0.97$ and $0.98$, on either side of the minimum at $0.949$. For $\kappa=1.9$ the stable leg is $0.996<\omega<1$, too wide a solitary wave for the boxes we have run; there the statement rests on the slope and on the NR proof, which agree.

\begin{table}[t]
\caption{Position of the minimum of $E/Q$ (the upper end of the real instability) at $q=1.1$, from the closed-form $Q(\omega)$, against the leading-order NR estimate $m/(\kappa-1)$ of Ref.~\cite{Khare2026cABS}.}
\label{tab:nr}
\begin{ruledtabular}
\begin{tabular}{c cc}
$\kappa$ & $\omega_{\min}$ (exact) & $m/(\kappa-1)$ (NR)\\
\hline
1.3  & 0.807 & 3.33\\
1.5  & 0.949 & 2.00\\
1.7  & 0.982 & 1.43\\
1.9  & 0.996 & 1.11\\
1.95 & 0.998 & 1.05\\
\end{tabular}
\end{ruledtabular}
\end{table}

\subsection{The threshold $\kappa_c(q)$ near $q=1$}
\label{sec:kappac}

The threshold of Fig.~\ref{fig:kappac} is a property of the closed-form charge alone, and near $q=1$ it can be obtained analytically. Write $\epsilon=(q-1)/q$, $c=\epsilon^{-1/2}$, $\kappa=1+\delta$ and $\eta=\delta/(1+\delta)$. At $\kappa=1$ the charge is elementary, eq.~(45) of Ref.~\cite{Khare2026cABS}:

\begin{equation}
\begin{split}
Q\big|_{\kappa=1} &=\frac{2c}{g^2}\arctan\frac{c\beta}{\omega},\\
\frac{dQ}{d\omega}\Big|_{\kappa=1} &= -\frac{2c^2m^2}{g^2\beta\,(\omega^2+c^2\beta^2)}<0,
\label{eq:Qk1}
\end{split}
\end{equation}

so $\kappa=1$ is spectrally stable at every $q$, as found. For $\epsilon\to0$, $Q|_{\kappa=1}=\pi/(g^2\sqrt\epsilon)-2\omega/(g^2\beta)+O(\epsilon)$: the first term comes from the region $y\sim\sqrt\epsilon$ of the charge integral, where the denominator $(1+\alpha^2y^2)^{\kappa+1}-(1-\alpha^2y^2)^{\kappa+1}/q$ reduces to $\epsilon+2(\kappa+1)\alpha^2y^2$, and the second from the rest of the range. For general $\kappa$ the same region gives, with the prefactor $(m-\omega)^{1/\kappa}/\sqrt{m^2-\omega^2}$ of the charge and the width $\sqrt{\epsilon/\alpha^2}$ of the region,
\begin{equation}
Q=\frac{A(\kappa)}{g^2}\,\epsilon^{-1/2+\eta}\,(m-\omega)^{-\eta}+b_0(\omega,\kappa)+O(\epsilon),
\end{equation}
with $A(\kappa)=\sqrt{\pi/2}\,\kappa^{-1}(\kappa+1)^{(2-\kappa)/2\kappa}\,\Gamma\big(\tfrac{2-\kappa}{2\kappa}\big)/\Gamma(1/\kappa)$, $A(1)=\pi$, and $b_0(\omega,\kappa)=C(\kappa,\omega)J(\kappa,\omega)$ the regular part of the charge, $J$ being the Hadamard finite part of the charge integral at $\epsilon=0$ (Appendix~\ref{app:b0}); $b_0(\omega,1)=-2\omega/\beta$. The singular term is independent of $\omega$ at $\kappa=1$ and increases with $\omega$ for $\kappa>1$; the regular term decreases. The slope vanishes where

\begin{equation}
\begin{split}
\eta\,A(\kappa)\Big(\frac{\epsilon}{m-\omega}\Big)^{\eta} &= \sqrt{\epsilon}\,(m-\omega)\Big[\frac{2m^2}{\beta^3}-\delta\,R(\omega)\Big], \\
R &= \partial_\kappa\partial_\omega b_0\big|_{\kappa=1},
\end{split}
\label{eq:thr}
\end{equation}

and $\kappa_c$ is the smallest $\kappa$ for which this has a solution, i.e.\ the minimum over $\omega$ of the solution $\delta(\omega)$. At leading order the right side is $\sqrt\epsilon\,F(\omega)$ with $F=2m^2(m-\omega)/\beta^3=2/[(1+\omega/m)^{3/2}(1-\omega/m)^{1/2}]$, which is smallest at $\omega^*=m/2$, where $F=8/3\sqrt3$. Expanding Eq.~\eqref{eq:thr} to the next two orders at $\omega^*$,

\begin{equation}
\begin{split}
\kappa_c - 1 &= c_1\sqrt{\epsilon} - c_1^2\,\epsilon\ln\epsilon + c_2\,\epsilon \\
&\quad + \tfrac{3}{2}c_1^3\,\epsilon^{3/2}\ln^2\epsilon + O(\epsilon^{3/2}\ln\epsilon),
\end{split}
\label{eq:kappac}
\end{equation}

\begin{equation}
\begin{split}
c_1 &= \frac{8}{3\sqrt{3}\,\pi} = 0.4901, \\
c_2 &= c_1^2\Big(\frac{7}{4}-2\ln 2\Big)-\frac{c_1 R(m/2)}{2\pi} = -0.121.
\end{split}
\end{equation}

The logarithms come from the factor $\epsilon^{\eta}$ of the singular term; the constant $\tfrac74-2\ln2$ collects $d\ln A/d\kappa|_{\kappa=1}=\ln2-\tfrac34$ (through $\psi(\tfrac12)-\psi(1)=-2\ln2$) and the $\ln(m-\omega^*)$ of the singular term; and $R(m/2)=2.6707$ is a finite-part integral of elementary functions, the $\kappa$-derivative at $\kappa=1$ of the regular part of the charge integral. Equation~\eqref{eq:kappac} reproduces the exact threshold to $5\times10^{-5}$ in relative terms at $q-1=10^{-5}$, to $2\times10^{-4}$ at $10^{-4}$ and to $0.4\%$ at $10^{-3}$; the exact fold is born at $\omega^*=0.502$, $0.503$ and $0.510$. The square root is the signature of the mechanism: as $q\to1$ the scalar term cancels the vector term at the center of the solitary wave, the charge is dominated by a region of width $\sqrt\epsilon$ in the profile variable, and the $\omega$-dependence of that region competes with the regular part of the charge only when $\delta\sim\sqrt\epsilon$. At the other end, for $q\ge7$, the fold is born at $\omega\to m$ and $\kappa_c=2$ is the non-relativistic threshold of Sec.~\ref{sec:nr}; the boundary $q=7$ follows from the slope of the charge at the edge at $\kappa=2$ (Sec.~\ref{sec:scan}).

\subsection{An oscillatory instability outside the V--K region}
\label{sec:osc}

The box-size sweep of Sec.~\ref{sec:krein} was extended to the points near the fold at $\kappa=1.9$, $q=1.1$, where $dQ/d\omega$ is small and negative. At $\omega=0.05$ the largest real part in the physical band did not behave like a Krein bubble: $0.174$ at $L=20$, $0.116$ at $L=40$, $0.092$ at $L=80$, then $0.0922$ at $L=160$ and $0.0922$ at $L=320$, while the bubbles beneath it fell from $0.033$ to $0.025$ to $0.011$ (Table~\ref{tab:oscconv}). The eigenvalue is $\lambda=0.0922+1.660i$ at $a=0.025$ and at $a=0.0125$, on boxes from $L=80$ to $320$. It is a complex quartet of the infinite-volume problem, an oscillatory instability with growth rate $0.092$ and frequency $1.66$, at a point where $dQ/d\omega=-0.018<0$ and where the V--K sign condition predicts nothing.

\begin{table}[t]
\caption{Convergence of the oscillatory eigenvalue at $\kappa=1.9$, $q=1.1$, $\omega=0.05$ (SLAC; dense diagonalization to $L=40$, the matrix-free method beyond). ``Next'' is the largest real part among the remaining eigenvalues of the physical band, i.e.\ the top of the Krein crowd.}
\label{tab:oscconv}
\begin{ruledtabular}
\begin{tabular}{cc cc}
$L$ & $a$ & $\lambda$ & next\\
\hline
20  & 0.025 & $0.1738+1.631i$ & 0.153\\
40  & 0.025 & $0.1159+1.672i$ & 0.093\\
80  & 0.025 & $0.0921+1.660i$ & 0.033\\
160 & 0.025 & $0.0922+1.660i$ & 0.025\\
320 & 0.025 & $0.0922+1.660i$ & 0.011\\
160 & 0.0125& $0.0922+1.660i$ & 0.025\\
\end{tabular}
\end{ruledtabular}
\end{table}

\begin{figure}[t]
\includegraphics[width=\columnwidth]{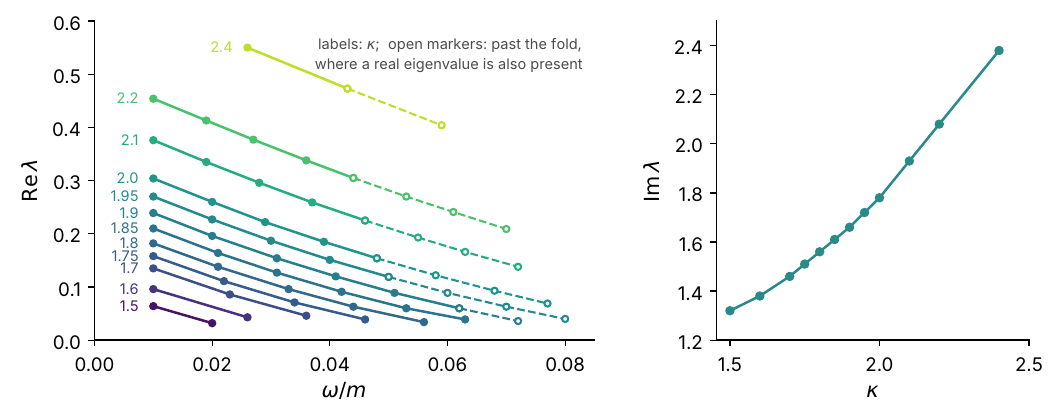}
\caption{The oscillatory instability at $q=1.1$. Left: growth rate versus $\omega$ for each $\kappa$ of Table~\ref{tab:osc}; open markers lie past the fold $dQ/d\omega=0$, where a real eigenvalue is also present. Right: its frequency versus $\kappa$.}
\label{fig:osc}
\end{figure}

Its extent was then mapped on a grid in $(\kappa,\omega)$ at $q=1.1$, fourteen values of $\kappa$ from $1.3$ to $2.4$ and up to eight values of $\omega$ from $0.01$ to just past the fold at each $\kappa$, at $L=160$ (Table~\ref{tab:osc} and Fig.~\ref{fig:osc}). For every $\kappa$ from $1.5$ to $2.2$ the quartet is present at $\omega=0.01$ and its growth rate decreases monotonically with $\omega$. For $\kappa\le2.0$ it merges into the Krein crowd at an upper edge that rises with $\kappa$: about $0.03$ at $\kappa=1.5$, $0.04$ at $1.6$, $0.05$ at $1.7$, $0.07$ at $1.8$, $0.09$ at $1.9$, $0.10$ at $2.0$; for $\kappa\ge2.1$ it is present at every $\omega$ probed, up to and past the fold. At fixed $\omega$ the growth rate increases with $\kappa$, close to linearly: at $\omega=0.01$ it is $0.064$, $0.096$, $0.135$, $0.158$, $0.182$, $0.210$, $0.239$, $0.270$, $0.304$, $0.376$, $0.454$ for $\kappa=1.5$, $1.6$, $1.7$, $1.75$, $1.8$, $1.85$, $1.9$, $1.95$, $2.0$, $2.1$, $2.2$, and at $\kappa=2.4$ it reaches $0.55$ at $\omega=0.026$. Extrapolating this line to zero places the tip of the region near $\kappa\approx1.35$; at $\kappa=1.4$, $\omega=0.01$ the largest real part is $0.033$, $1.6$ times the top of the crowd and consistent with the extrapolation but not separable from the crowd at this $L$, and at $\kappa=1.3$ nothing stands above the crowd. The frequency is nearly independent of $\omega$ at fixed $\kappa$ and drifts smoothly with $\kappa$, from $1.32$ at $\kappa=1.5$ to $2.38$ at $\kappa=2.4$, which is the behavior of a single internal mode followed across the family. The region is a wedge in the $(\omega,\kappa)$ plane with its point toward small $\kappa$ (Fig.~\ref{fig:map}, right panel). It is not tied to the fold: at $\kappa\le1.8$ the whole wedge lies below the fold, from $\kappa\approx1.85$ on its upper edge overruns the fold (at $\kappa=1.9$, $0.087$ against $0.062$), and for $\kappa\ge2.1$ it covers the whole interval between $\omega=0$ and the fold, so that there the oscillatory instability continues without interruption into the region of the real one, and the two are present together on the far side of the fold. Eleven points of the grid were recomputed densely on odd grids, with the wave centered on a site and on a bond, at $L=80$ ($a=0.05$ and $0.025$) and $L=160$ ($a=0.05$). At $a=0.025$ the two centerings give the same eigenvalue to four digits, and away from the upper edge it reproduces the entries of Table~\ref{tab:osc} to within $0.001$ (for example $0.1351+1.461i$, $0.2389+1.676i$ and $0.3039+1.809i$ at $\omega=0.01$, $\kappa=1.7$, $1.9$, $2.0$); at $a=0.05$ the site-centered growth rate is low by up to $13\%$, so that at these points the spacing, not the centering, is what matters. Near the upper edge the growth rate depends on the box, as expected where the quartet merges into the Krein crowd: at $\kappa=1.5$, $\omega=0.02$ it is $0.044$ at $L=80$ and $0.031$ at $L=160$, against $0.032$ in the table, at $\kappa=1.7$, $\omega=0.036$ it is $0.058$ and $0.043$, against $0.046$, and at $\kappa=2.0$, $\omega=0.077$ it is $0.064$ at $L=80$, against $0.069$.

\begin{table*}[t]
\caption{Growth rate ${\rm Re}\,\lambda$ of the oscillatory instability at $q=1.1$ on the $(\kappa,\omega)$ grid (SLAC, $L=160$, $a=0.025$); a dash means no eigenvalue above the Krein crowd ($0.01$ to $0.02$ at this $L$). Each entry is $\omega$: ${\rm Re}\,\lambda$. The frequency ${\rm Im}\,\lambda$ is given in the last column (mean over the row; it varies by less than $0.02$ along a row). Six entries were recomputed at $L=320$: the quartets at $(\kappa,\omega)=(1.6,0.010)$, $(1.8,0.033)$, $(2.0,0.010)$ and $(2.2,0.044)$ returned $0.0964$, $0.0957$, $0.3051$ and $0.3064$, and the two points just outside the edge, $(1.75,0.058)$ and $(1.9,0.082)$, where the largest real part at $L=160$ was $0.028$ and $0.030$, returned $0.016$ at both, indistinguishable from the top of the crowd, which itself fell from $0.02$ to $0.007$. The entries at $(1.85,0.021)$ and $(1.9,0.051)$ were confirmed at $L=320$ earlier.}
\label{tab:osc}
\footnotesize\setlength{\tabcolsep}{3.5pt}
\begin{ruledtabular}
\begin{tabular}{c cccccccc c}
$\kappa$ & \multicolumn{8}{c}{$\omega$: ${\rm Re}\,\lambda$} & ${\rm Im}\,\lambda$\\
\hline
1.3  & 0.010: -- & 0.020: -- & 0.030: -- & & & & & & \\
1.4  & 0.010: 0.033$^{\rm a}$ & 0.020: -- & 0.030: -- & & & & & & \\
1.5  & 0.010: 0.064 & 0.020: 0.032 & 0.030: -- & & & & & & 1.32\\
1.6  & 0.010: 0.096 & 0.026: 0.043 & 0.043: -- & 0.059: -- & 0.075: -- & 0.092: -- & 0.108: -- & 0.125: -- & 1.38\\
1.7  & 0.010: 0.135 & 0.023: 0.086 & 0.036: 0.046 & 0.050: -- & 0.063: -- & 0.076: -- & 0.089: -- & 0.102: -- & 1.46\\
1.75 & 0.010: 0.158 & 0.022: 0.111 & 0.034: 0.071 & 0.046: 0.039 & 0.058: -- & 0.071: -- & 0.083: -- & 0.095: -- & 1.51\\
1.8  & 0.010: 0.182 & 0.021: 0.138 & 0.033: 0.096 & 0.044: 0.063 & 0.056: 0.034 & 0.067: -- & 0.078: -- & 0.090: -- & 1.56\\
1.85 & 0.010: 0.210 & 0.021: 0.164 & 0.031: 0.127 & 0.042: 0.091 & 0.053: 0.060 & 0.063: 0.039 & 0.074: -- & 0.085: -- & 1.61\\
1.9  & 0.010: 0.239 & 0.020: 0.196 & 0.031: 0.154 & 0.041: 0.120 & 0.051: 0.089 & 0.062: 0.060 & 0.072: 0.036 & 0.082: -- & 1.66\\
1.95 & 0.010: 0.270 & 0.020: 0.227 & 0.030: 0.187 & 0.040: 0.151 & 0.050: 0.119 & 0.060: 0.089 & 0.070: 0.063 & 0.080: 0.040 & 1.72\\
2.0  & 0.010: 0.304 & 0.020: 0.260 & 0.029: 0.222 & 0.039: 0.185 & 0.048: 0.154 & 0.058: 0.122 & 0.068: 0.093 & 0.077: 0.069 & 1.78\\
2.1  & 0.010: 0.376 & 0.019: 0.335 & 0.028: 0.296 & 0.037: 0.259 & 0.046: 0.225 & 0.055: 0.193 & 0.063: 0.166 & 0.072: 0.138 & 1.93\\
2.2  & 0.010: 0.454 & 0.019: 0.413 & 0.027: 0.377 & 0.036: 0.338 & 0.044: 0.305 & 0.053: 0.270 & 0.061: 0.241 & 0.070: 0.209 & 2.08\\
2.4  & 0.010: --$^{\rm b}$ & 0.026: 0.550 & 0.043: 0.473 & 0.059: 0.404 & & & & & 2.38\\
\end{tabular}
\end{ruledtabular}
$^{\rm a}$ $1.6$ times the top of the crowd; not separable from it at $L=160$.\quad
$^{\rm b}$ Not found with shifts up to ${\rm Re}\,\sigma=0.3$; the trend along the row predicts a growth rate near $0.6$, beyond the reach of those shifts.
\end{table*}

\begin{figure}[t]
\includegraphics[width=\columnwidth]{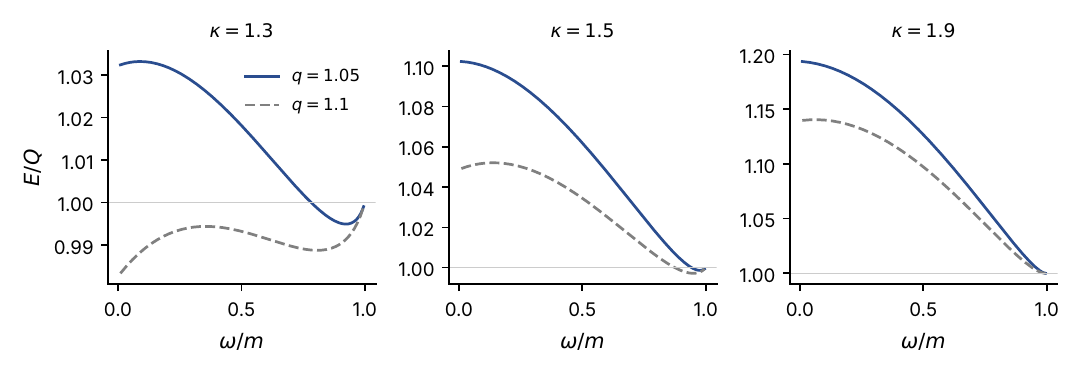}
\caption{$E/Q$ versus $\omega$ at $q=1.05$ (solid) and $q=1.1$ (dashed) for $\kappa=1.3$, $1.5$ and $1.9$, from the closed-form expressions of Ref.~\cite{Khare2026cABS}. At $q=1.05$ the curve is monotone decreasing for $\kappa\ge1.9$, and for $\kappa=1.5$ down to its minimum at $\omega=0.976$; only $\kappa=1.3$ keeps a rising leg, below $\omega=0.09$ and above $0.92$.}
\label{fig:EQq105}
\end{figure}

Two further facts about it. First, it occupies a window in $q$. The search that maps the wedge at $q=1.1$ was repeated at $q=1.05$, $1.075$, $1.125$, $1.15$ and $1.2$ (Table~\ref{tab:qwindow}). At $q=1.075$ the quartet is present at every point probed below the fold, for $\kappa$ from $1.6$ to $2.2$, with growth rates $1.6$ to $2$ times those at $q=1.1$ ($0.194$ against $0.096$ at $\kappa=1.6$, $\omega=0.01$; $0.748$ against $0.454$ at $\kappa=2.2$), the largest in this study. At $q=1.125$ it is absent at $\kappa=1.6$, $1.8$ and $1.9$ and present at $\kappa=2.0$ and $2.2$, with growth rates about a quarter of those at $q=1.1$ ($0.079$ against $0.304$ at $\kappa=2.0$; $0.176$ against $0.454$ at $\kappa=2.2$). At $q=1.15$ and $1.2$ it is absent at every point probed, $\kappa=1.9$, $2.2$ and $2.4$. At $q=1.05$ it is present at $\kappa=1.9$, but there the question has changed: the inverted S of $E/Q$ has straightened out, $dQ/d\omega>0$ for every $\omega$ at $\kappa\ge1.9$ and for $0<\omega<0.976$ at $\kappa=1.5$ (Fig.~\ref{fig:EQq105}), and the SLAC spectrum at $\kappa=1.9$, $\omega=0.03$ has a real eigenvalue $2.30$ beside the quartet. The sign rule itself holds at $q=1.05$ at every point checked (seven points, $\kappa=1$ to $1.9$, on both sides of each fold). The picture is therefore the following. As $q$ decreases toward $1$ the wedge grows, in extent and in growth rate, until at $q\simeq1.05$ the region $dQ/d\omega>0$ expands to cover it; as $q$ increases the wedge retreats toward large $\kappa$, its tip moving from $\kappa\approx1.35$ at $q=1.1$ to $\kappa\approx2$ at $q=1.125$, and it is gone by $q=1.15$ for every $\kappa$ up to $2.4$. Its frequency rises with $q$ throughout, from ${\rm Im}\,\lambda\approx1.2$ to $1.6$ at $q=1.075$ through $1.3$ to $2.4$ at $q=1.1$ to $2.0$ to $2.4$ at $q=1.125$. The statement that the sign condition is sufficient but not necessary thus holds on the window $1.05<q<1.15$ and, as far as we have looked, nowhere else. Second, the search with shifts at ${\rm Re}\,\sigma=0.15$ misses the quartet wherever its growth rate exceeds about $0.3$, since the Krein crowd at ${\rm Re}\,\lambda\approx0.02$ is then nearer to the shift than the quartet is; the entries for $\kappa\ge2.1$ at $q=1.1$ and for $\kappa\ge1.9$, $\omega\le0.02$ at $q=1.075$ were obtained with shifts at ${\rm Re}\,\sigma$ between $0.3$ and $0.55$ placed at the frequency expected from the neighboring entries, and each was recovered identically from two different shifts. The quartet lives where the scalar term nearly cancels the vector term, $1-1/q\to0$, which is also where the solitary waves are largest.

\begin{table}[t]
\caption{The oscillatory instability at neighboring values of $q$ (SLAC, $L=160$, $a=0.025$): ${\rm Re}\,\lambda$ and, in parentheses, ${\rm Im}\,\lambda$ where a quartet stands above the Krein crowd; a dash where nothing does. Every point listed has $dQ/d\omega<0$ except those at $q=1.05$, where $dQ/d\omega>0$ (see text).}
\label{tab:qwindow}
\begin{ruledtabular}
\begin{tabular}{c c lll}
$q$ & $\kappa$ & \multicolumn{3}{c}{$\omega$: ${\rm Re}\,\lambda$ (${\rm Im}\,\lambda$)}\\
\hline
1.05  & 1.9 & 0.01: 0.074 (1.08) & 0.03: 0.108 (1.19) & \\
1.075 & 1.6 & 0.01: 0.194 (1.16) & 0.03: 0.092 (1.24) & \\
      & 1.8 & 0.01: 0.299 (1.21) & 0.02: 0.216 (1.27) & \\
      & 1.9 & 0.01: 0.385 (1.26) & 0.02: 0.287 (1.32) & \\
      & 2.0 & 0.01: 0.492 (1.34) & 0.02: 0.380 (1.39) & \\
      & 2.2 & 0.01: 0.748 (1.57) & 0.02: 0.626 (1.57) & \\
1.125 & 1.6 & 0.01: -- & 0.03: -- & 0.06: --\\
      & 1.8 & 0.01: -- & 0.03: -- & 0.06: --\\
      & 1.9 & 0.01: -- & 0.03: -- & 0.06: --\\
      & 2.0 & 0.01: 0.079 (2.02) & 0.03: -- & 0.06: --\\
      & 2.2 & 0.01: 0.176 (2.37) & 0.03: 0.120 (2.31) & 0.06: --\\
1.15  & 1.9 & 0.01: -- & 0.03: -- & \\
      & 2.2 & 0.01: -- & 0.03: -- & \\
      & 2.4 & 0.01: -- & 0.03: -- & \\
1.2   & 1.9 & 0.01: -- & 0.03: -- & \\
      & 2.2 & 0.01: -- & 0.03: -- & \\
      & 2.4 & 0.01: -- & 0.03: -- & \\
1.3   & 1.9 & 0.01: -- & 0.03: -- & \\
\end{tabular}
\end{ruledtabular}
\end{table}

The mechanism is suggested by the frequency. With ${\rm Im}\,\lambda$ between $1.3$ and $2.4$ the quartet sits inside the overlap of the two continuum branches, $|{\rm Im}\,\lambda|>m+\omega$, where an internal mode of one branch is embedded in the continuum of the other; the two carry opposite Krein signature, and such an embedded eigenvalue bifurcates into a complex quartet under perturbation, with a growth rate set by the coupling of the mode to the continuum. At $q=1.05$ the frequency, $1.08$ at $\omega=0.01$, is just above the edge of the overlap at $m+\omega=1.01$, which is where such a mode would enter. Bifurcation from an embedded threshold is a known possibility: for the small-amplitude Soler waves, $\omega\to m$, Boussa\"id and Comech \cite{Boussaid2019} showed that eigenvalues off the imaginary axis can emerge from the thresholds $\pm2mi$ only if the operator $\mathfrak l_-$ of the non-relativistic limit has a threshold resonance or nonzero eigenvalues below the edge of its essential spectrum (their Theorem~2.2). The cABS wedge lies at small $\omega$, far from that regime, and whether it arises in the same way is not established. In the SS and VV models the instabilities found at small $\kappa$ and small $\omega$ on the positive branch lie inside the gap, below both continuum branches \cite{JacobsKhareCooperSS,JacobsKhareCooperVV}, whereas the cABS waves also have embedded ones at small $q$ (Sec.~\ref{sec:smallk}). The finite-box Krein bubbles are the same collision between a box mode and a box mode, which is why their real parts vanish as $1/L$ while the quartet's does not. A direct confirmation would be to follow the internal mode in $q$ and watch it leave the continuum; we have not done this.

\begin{table*}[t]
\caption{Confirmed oscillatory instabilities of the cABS waves at small $\kappa$ and small $\omega$ (SLAC, odd grids; confirmed on a box of twice the size and at half the spacing). Each entry gives the largest growth rate with its eigenvalue $\lambda$, on the line below it the frequencies $\omega$ at which a confirmed mode is present, and whether it lies inside the gap (g, $|{\rm Im}\,\lambda|<m-\omega$) or is embedded in the continuum (e). The scan covers $\omega\le0.06$ for $\kappa\le0.2$ and $\omega\le0.1$ for $\kappa\ge0.3$. The row $q=\infty$ is the VV model, from Ref.~\cite{JacobsKhareCooperVV}. $^a$One mode that crosses from the gap into the continuum at $\omega\approx0.025$.}
\label{tab:smallk}
\footnotesize\setlength{\tabcolsep}{6pt}
\begin{ruledtabular}
\begin{tabular}{c ccccc}
$q$ & $\kappa=0.05$ & $0.1$ & $0.2$ & $0.3$ & $0.5$ to $1.2$\\
\hline
1.1 & \begin{tabular}[t]{@{}c@{}}e $0.031+2.12i$\\$0.0025\text{--}0.0175$\end{tabular} & \begin{tabular}[t]{@{}c@{}}e $0.060+2.23i$\\$0.0075\text{--}0.025$\end{tabular} & none & none & none\\[3pt]
1.5 & \begin{tabular}[t]{@{}c@{}}g $0.0105+0.889i$\\$0.0175$\\e $0.017+1.26i$\\$0.0025\text{--}0.0075$\end{tabular} & \begin{tabular}[t]{@{}c@{}}e $0.029+1.17i$\\$0.0025\text{--}0.025$\end{tabular} & \begin{tabular}[t]{@{}c@{}}e $0.031+1.44i$\\$0.0025\text{--}0.0125$\end{tabular} & none & none\\[3pt]
2 & \begin{tabular}[t]{@{}c@{}}g $0.0054+0.727i$\\$0.010\text{--}0.020$\\e $0.010+1.04i$\\$0.005$\end{tabular} & \begin{tabular}[t]{@{}c@{}}g $0.0205+0.963i$\\$0.020\text{--}0.030$\\e $0.024+1.14i$\\$0.0025\text{--}0.0075$\end{tabular} & \begin{tabular}[t]{@{}c@{}}e $0.038+1.17i$\\$0.0025\text{--}0.030$\end{tabular} & none & none\\[3pt]
5 & \begin{tabular}[t]{@{}c@{}}g $0.0051+0.729i$\\$0.010\text{--}0.020$\end{tabular} & \begin{tabular}[t]{@{}c@{}}g $0.0130+0.937i$\\$0.0075\text{--}0.035$\end{tabular} & \begin{tabular}[t]{@{}c@{}}g $0.0231+0.958i$\\$0.015\text{--}0.035$\end{tabular} & \begin{tabular}[t]{@{}c@{}}e $0.0215+1.028i$\\$0.0025\text{--}0.0375$\end{tabular} & none\\[3pt]
20 & none & \begin{tabular}[t]{@{}c@{}}g $0.0083+0.872i$\\$0.0125\text{--}0.035$\end{tabular} & \begin{tabular}[t]{@{}c@{}}g $0.0166+0.895i$\\$0.0325\text{--}0.0475$\end{tabular} & \begin{tabular}[t]{@{}c@{}}g/e$^a$ $0.0166+0.975i$\\$0.0125\text{--}0.0425$\end{tabular} & none\\[3pt]
$\infty$ & none & \begin{tabular}[t]{@{}c@{}}g $0.0073+0.853i$\end{tabular} & \begin{tabular}[t]{@{}c@{}}g $0.0144+0.877i$\end{tabular} & \begin{tabular}[t]{@{}c@{}}g $0.0152+0.960i$\end{tabular} & none\\
\end{tabular}
\end{ruledtabular}
\end{table*}

\subsection{Small $\kappa$ and small $\omega$}
\label{sec:smallk}

The scan points of Table~\ref{tab:scan} at $\kappa\le1$ all lie at $\omega\ge0.3$, and the sign condition says nothing about oscillatory instabilities. The corner of small $\kappa$ and small $\omega$ is where the SS and VV waves carry a weak oscillatory instability inside the gap \cite{JacobsKhareCooperSS,JacobsKhareCooperVV}, so we scanned it directly at $q=1.1$, $1.5$, $2$, $5$ and $20$. For $\kappa=0.05$, $0.1$ and $0.2$ the frequencies were $0.0025\le\omega\le0.06$ in steps of $0.0025$; for $\kappa=0.3$, $0.5$, $0.75$, $1.0$ and $1.2$ they were the twelve values $0.0025$ to $0.0575$ in the same steps together with $0.08$ and $0.1$. The SLAC spectrum was computed densely on odd grids, on boxes $L=80$ and $160$ at a spacing $a$ between $0.05$ and $0.15$ chosen by the width of the wave, and every candidate was recomputed on a box of twice the size and at half the spacing. A mode counts as confirmed when the same eigenvalue, to within $0.03$ and with its real part to within $15\%$, is found on all three; outside the gap, where the Krein crowd lives, only modes with growth rate above $0.01$ were followed. As a control, at $q=10^6$ the cABS code reproduces the VV quartets of Ref.~\cite{JacobsKhareCooperVV} at $\kappa=0.1$, $\omega=0.0075$, $0.015$ and $0.035$ to the digits quoted.

The result is Table~\ref{tab:smallk}. At $\kappa\le0.3$ every $q$ we scanned has unstable waves, and for $0.5\le\kappa\le1.2$ none does at $\omega\le0.1$. Two kinds of mode are present. The first lies inside the gap and is the continuation of the VV quartet: at fixed $\kappa$ its frequency stays fixed across its band of $\omega$, and its growth rate rises as $q$ decreases from $\infty$ to $2$, at $\kappa=0.1$ from $0.0073$ to $0.0083$, $0.013$ and $0.021$; at $q=1.5$ it survives at a single point and at $q=1.1$ it is absent. The second is embedded in the continuum, mostly above $m+\omega$, in the overlap of the two branches where the wedge of Sec.~\ref{sec:osc} also lives. It is the stronger of the two at $q\le2$, reaching $0.060+2.23i$ at $q=1.1$, $\kappa=0.1$, and is absent at $\kappa\le0.2$ for $q=5$ and $20$; at $\kappa=0.3$ it appears at $q=5$, and at $q=20$ the in-gap mode itself crosses into the lower continuum branch as $\omega$ increases. The upper end in $\kappa$ thus lies between $0.1$ and $0.2$ at $q=1.1$, between $0.2$ and $0.3$ at $q=1.5$ and $2$, and between $0.3$ and $0.5$ at $q=5$ and $20$, as for the VV model, where it is $0.35<\kappa<0.4$ \cite{JacobsKhareCooperVV}. Within these ranges the instability is not present at every frequency, and at $q=1.1$, $\kappa=0.05$ it occupies two separate bands. All these waves have $dQ/d\omega<0$ and are bound, $E/Q<m$ (Sec.~\ref{sec:scan}), so neither the sign condition nor binding detects them.

The same scan also shows real eigenvalues at $q\le5$ and $\kappa=0.75$ to $1.2$, for example $0.034$ at $q=1.1$, $\kappa=1.2$. They do not change from $L=80$ to $160$ but vanish at half the spacing: they are the Peierls--Nabarro pair of the translation mode discussed above, and not instabilities of the continuum problem.

\subsection{What the spectrum does not establish}

The statements above are about the linearized operator. Where no eigenvalue with ${\rm Re}\,\lambda>0$ is found, the solitary wave is spectrally stable, and three things are left open. On the boundary curves themselves ($dQ/d\omega=0$, and the edge of the wedge) the generalized kernel grows and perturbations can grow algebraically in $t$ without any eigenvalue leaving the axis; the boundary is a set of measure zero but it is where the two sides meet. Spectral stability does not imply nonlinear (orbital) stability: for NLS-type problems the two are linked through the sign of $dQ/d\omega$, but for the NLDE the energy is not bounded below and no such theorem is available. And the linearization says nothing about collisions or large perturbations, the third category of Sec.~4.1 of Ref.~\cite{Khare2026cABS}.

\section{Conclusions and outlook}
\label{sec:conclusions}

The difficulty that Ref.~\cite{Khare2026cABS} reports in taking the continuum limit of the linearized NLDE has a definite origin and a definite cure. The spurious eigenvalues of the naive discretization are the bound states of the doubler species in the soliton background; they are real, of order one, spacing-independent, and identical to the spectrum of the continuum stability operator evaluated at the reflected profile $\psi_0(-x)$. Lifting the doublers in the chirality-preserving channel, as the chiral disordered operator does, trades a real spurious eigenvalue for a complex spectrum with no stability content, in accord with the channel criterion of Ref.~\cite{Jacobs2026CDF}. Lifting them in the mass channel (Wilson) or removing them nonlocally (SLAC) gives a physical spectrum that converges in $a$ and $L$, once the finite-volume Krein bubbles, which are complex and scale as $1/L$, are separated by a box-size sweep from anything that does not scale.

With the spectrum in hand, the stability map of the cABS model has two regions. A real unstable eigenvalue is present at every point tested with $dQ/d\omega>0$, equivalently where $E/Q$ decreases with $\omega$, and at none with $dQ/d\omega<0$; the surmise of Ref.~\cite{Khare2026cABS} is confirmed, the V--K sign condition is seen to hold, its NR version is seen to be the same statement near $\omega=m$, and $E/Q<1$ is seen to be a criterion for binding, not for stability. Below a threshold $\kappa_c(q)$, which rises from $1+0.49\sqrt{(q-1)/q}$, with computable logarithmic corrections, near $q=1$ to the non-relativistic value $2$ at $q=7$, the sign condition is never met and no solitary wave carries a real unstable eigenvalue. The waves there are spectrally stable at every frequency we scanned except at small $\kappa$ and small $\omega$: for $\kappa\le0.3$ and $\omega\lesssim0.05$ weak oscillatory instabilities, with growth rates up to $0.06$, are present at every $q$ from $1.1$ to $20$, inside the gap at large $q$ and embedded in the continuum at small $q$, while for $0.5\le\kappa\le1.2$ there are none at $\omega\le0.1$. Below $\kappa_c$ every solitary wave is also bound, $E/Q<m$, so the small-$\kappa$ waves are bound and unstable. Since $\kappa_c=2$ for $q\ge7$, the pure VV model, the $q\to\infty$ limit of the cABS model, carries no real instability on $0<\kappa<2$, as a direct check at $q=10^6$ confirms, and it shares the weak small-$\kappa$ instability inside the gap \cite{JacobsKhareCooperVV}; the SS model is treated in Ref.~\cite{JacobsKhareCooperSS}. The sign condition is sufficient but not necessary. At $q=1.1$ and small $\omega$ an oscillatory instability occupies a wedge in the $(\omega,\kappa)$ plane from $\kappa\approx1.4$ upward, with growth rates that grow with $\kappa$ to $0.55$ at $\kappa=2.4$, converged in spacing and in box size; it is confined to the window $1.05<q<1.15$, swallowed by the real instability as $q\to1$ and closing on its own above $q=1.125$, and it is the kind of instability the V--K criterion is known not to see.

Several questions follow. The boundary of the real instability is computable from the closed-form $Q(\omega)$ of Ref.~\cite{Khare2026cABS} without diagonalization; the boundary of the oscillatory one is not, and the obvious next step is to locate the internal mode responsible for it and follow it in $q$. The same lattice analysis applies verbatim to the gABS model \cite{Khare2026gABS}, to the pure SS and VV models, to the SS$+$VV combination and to models with a pseudoscalar (PP) term, and to the double-humped solutions whose instability was inferred from time evolution in the SS model \cite{Shao2014}; whether the sign condition is sufficient, and whether it is also necessary, has to be settled for each interaction separately, since the only theorem available is for the SS model. Finally, a Ginsparg--Wilson (overlap) derivative, which lifts the doublers in the mass channel while keeping a modified chiral symmetry, would be the natural reference discretization for the NLDE stability problem.

\begin{acknowledgments}
One of us (AK) is grateful to the Indian National Science Academy (INSA) for the award of the INSA Honorary Scientist position at Savitribai Phule Pune University.
\end{acknowledgments}

\appendix
\section{The regular part of the charge and the constant $R(m/2)$}
\label{app:b0}

With $m=g=1$, $a=\alpha^2=(1-\omega)/(1+\omega)$ and $y=\tanh(\kappa\beta x)$, the charge is $Q=C\,I$ with $C=\frac{2}{\kappa\beta}[(\kappa+1)(1-\omega)]^{1/\kappa}$ and $I=\int_0^1(1+ay^2)(1-y^2)^{1/\kappa-1}D^{-1/\kappa}dy$, $D=(1+ay^2)^{\kappa+1}-(1-ay^2)^{\kappa+1}/q$. For $\epsilon=(q-1)/q\to0$ the integral splits into the region $y\sim\sqrt\epsilon$, which gives the singular term of Sec.~\ref{sec:kappac}, and the region $y\sim1$, where $D\to D_0=(1+ay^2)^{\kappa+1}-(1-ay^2)^{\kappa+1}=2(\kappa+1)ay^2[1+O(y^4)]$. The outer integral diverges at $y\to0$ for $\kappa<2$ and its finite part is
\begin{align}
J(\kappa,\omega)=\int_0^1\Big[(1+ay^2)(1-y^2)^{\frac1\kappa-1}D_0^{-1/\kappa}&-c\,y^{-2/\kappa}\Big]dy\nonumber\\
&+\frac{c\,\kappa}{\kappa-2},
\end{align}
with $c=[2(\kappa+1)a]^{-1/\kappa}$,
the analytic continuation in $1/\kappa$ of the convergent integral for $\kappa>2$; the matching of the two regions is explicit and the cutoff-dependent terms cancel. At $\kappa=1$ the subtracted integrand is the constant $\tfrac14$ and $J(1,\omega)=\tfrac14-\tfrac1{4a}=-\omega/2(1-\omega)$, so $b_0(\omega,1)=C J=-2\omega/\beta$, the regular term of Eq.~\eqref{eq:Qk1}. Differentiating in $\kappa$ at $\kappa=1$, with $u=ay^2$,
\begin{align}
J_\kappa(\omega)&=\int_0^1\Big\{\frac{1+u}{4u}\Big[\ln(4u)-\ln(1-y^2)-\frac{\Delta(u)}{4u}\Big]\nonumber\\
&\qquad\quad-\frac{\ln(4u)-\frac12}{4u}\Big\}dy-\frac{\ln(4a)+\frac32}{4a},\nonumber\\
\Delta(u)&=(1+u)^2\ln(1+u)-(1-u)^2\ln(1-u),\\
\partial_\kappa b_0\big|_{\kappa=1}&=\frac{2\omega}{\beta}\Big[\frac12+\ln 2(1-\omega)\Big]+\frac{4(1-\omega)}{\beta}J_\kappa(\omega),\nonumber\\
R(\omega)&=\frac{d}{d\omega}\,\partial_\kappa b_0\big|_{\kappa=1}.
\end{align}
The integrand of $J_\kappa$ is finite at $y\to0$ and the integral converges. At $\omega=\tfrac12$ ($a=\tfrac13$): $J_\kappa=-0.7062785$, $\partial_\kappa b_0=-1.0537301$, $R(\tfrac12)=2.6707228$, which gives $c_2=-0.1210$ in Eq.~\eqref{eq:kappac}.

\bibliography{cabs_lattice_stability_final}

\end{document}